%% file: main.tex
\documentclass[journal]{IEEEtran}
\usepackage[T1]{fontenc}
\IEEEoverridecommandlockouts

\usepackage{cite}
\usepackage{amsmath,amssymb,amsfonts}
\usepackage{algorithm}
\usepackage{algorithmicx}
\usepackage{algpseudocode}
\usepackage[caption=false,font=footnotesize]{subfig}
\usepackage{url}
\usepackage{float}
\usepackage{placeins}
\usepackage{stfloats}
\usepackage{flushend}

\usepackage{graphicx}
\usepackage{tikz}
\usepackage{textcomp}
\usepackage{xcolor}

\usepackage{booktabs}

\usepackage{comment}

\AtBeginDocument{%
    \flushbottom
    \setlength{\parskip}{0pt plus 0.2pt minus 0.05pt}%
    \setlength{\abovedisplayskip}{6pt plus 1pt minus 2pt}%
    \setlength{\belowdisplayskip}{6pt plus 1pt minus 2pt}%
    \setlength{\abovedisplayshortskip}{3pt plus 1pt minus 1pt}%
    \setlength{\belowdisplayshortskip}{4pt plus 1pt minus 1pt}%
}

\def\BibTeX{{\rm B\kern-.05em{\sc i\kern-.025em b}\kern-.08em
    T\kern-.1667em\lower.7ex\hbox{E}\kern-.125emX}}

\definecolor{orange}{RGB}{255,140,0}

\begin{document}

\title{CARL: Flow-Progress-Aware Coordinated Congestion Control for Cross-Datacenter RDMA}

\author{\mbox{Huaqing~Tu,~\IEEEmembership{Member,~IEEE}},\hspace{0.65em}%
\mbox{Jinpeng~Xu},\hspace{0.65em}%
\mbox{Zhenguo~Ma},\hspace{0.65em}%
\mbox{Bo~Ma},\hspace{0.65em}%
\mbox{Chao~Chen},\hspace{0.65em}%
\mbox{Hongli~Xu,~\IEEEmembership{Member,~IEEE}},\hspace{0.65em}%
\mbox{Chuanhuang~Li,~\IEEEmembership{Member,~IEEE}}
\IEEEcompsocitemizethanks{
\IEEEcompsocthanksitem The corresponding author of this paper is Chuanhuang Li. This work was supported by Zhejiang Provincial Science and Technology Innovation Key Project (2023R5211), the National Natural Science Foundation of China (62401506, 62301488, 62302446, W2421086), the Zhejiang Provincial Natural Science Foundation of China (LZ25F010003, LQN26F020066), Zhejiang Provincial Key Research and Development Program (2025C02038, 2026SDXT01, 2026C02A1244), Central Government Guiding Funds for Local Science and Technology Development (2025ZY01069, 2026ZY01018), Zhejiang Association for Science and Technology Youth Talent Support Project (ZJSKXQT2026105).
\IEEEcompsocthanksitem H. Tu, J. Xu, B. Ma, C. Chen, and C. Li are with the School of
Information and Electronic Engineering,
Zhejiang Gongshang University, Hangzhou, 310018,
China. (e-mail: \mbox{thq@mail.zjgsu.edu.cn};
\mbox{xupeng7858@163.com};\hspace{0.33em}%
\mbox{mabo@zjgsu.edu.cn};\hspace{0.33em}%
\mbox{eckio\_491@zjgsu.edu.cn};
\mbox{chuanhuang\_li@pop.zjsu.edu.cn}).
\IEEEcompsocthanksitem H. Xu is with the University of Science and Technology of China,
Hefei, Anhui, China, 230027. H. Xu is also with Suzhou Institute for
Advanced Research, University of Science and Technology of China,
Suzhou, Jiangsu, China, 215123 (e-mail: \mbox{xuhongli@ustc.edu.cn}).
\IEEEcompsocthanksitem Z. Ma is with China University of Mining and Technology,
Xuzhou, Jiangsu, China (e-mail: \mbox{cs\_zgma@cumt.edu.cn}).
}}

\maketitle
\input{abs}

\section{Introduction}\label{sec:intro}
\input{intro}

\section{Background and Motivation}\label{sec:motiva}

\input{motivation}

\section{CARL Design}\label{sec:design}
\input{design}

\section{Evaluation}\label{sec:eva}

\input{evaluation}

\section{Related Work}\label{sec:related-work}
\input{related_work}

\section{Conclusion}\label{sec:conclusion}
\input{conclusion}

\bibliographystyle{IEEEtran}
\bibliography{references}

\end{document}

%% file: abs.tex
\begin{abstract}
Remote direct memory access (RDMA) supports high-throughput
transfers across datacenters with low CPU overhead.
At a shared wide-area network (WAN) egress, long
round-trip times allow packets from elephant flows to
accumulate before senders react to congestion. Newly
arriving, latency-sensitive mice flows then wait behind
these packets. Existing cross-datacenter RDMA congestion control schemes improve congestion responsiveness by shortening feedback paths. However, rate regulation alone does not address how competing mice and elephant flows share transmission opportunities at the WAN egress. Even a
high-priority packet must wait if earlier transfers
have filled the WAN admission window.
We present CARL, a flow-progress-aware coordinated
congestion control scheme for cross-datacenter RDMA.
Without prior knowledge of flow sizes, CARL uses flow
progress to prioritize a limited amount of data at the
start of each transfer and reserve WAN admission space
for it. This differentiated service reduces queueing
delays for mice flows while preserving transmission
opportunities for elephant flows. The source datacenter
interconnect (DCI) switch provides local congestion
feedback. Both DCIs adjust the shared window based on
forwarding progress and buffer pressure at the destination.
In NS3 simulations, the maximum reduction in the
99th-percentile completion time of mice flows ranged
from 29.7\% to 73.3\% across three baselines DCQCN,
BiCC, and LSCC. CARL achieved the highest WAN link
utilization in every tested configuration, peaking at 87.9\%.
\end{abstract}

\begin{IEEEkeywords}
Cross-datacenter RDMA, coordinated congestion control,
flow-progress-aware scheduling, 
flow completion time.
\end{IEEEkeywords}

%% file: intro.tex
Remote direct memory access (RDMA) enables direct data
transfers between the memories of remote hosts with
minimal CPU involvement. Through kernel bypass and
hardware offloading, RDMA provides high throughput and
low latency while reducing host CPU overhead, making it
particularly attractive for large-scale storage systems
and distributed computing~\cite{carlx_azure2023}.
As datacenter applications continue to grow in scale,
networks must simultaneously accommodate latency-sensitive
requests and bandwidth-intensive data transfers.
Within a datacenter, short round-trip times (RTTs)
allow congestion control mechanisms to detect congestion
and adjust sender transmission rates promptly, helping
maintain the performance of RDMA communication.

The growing demand for geographically distributed storage
and cross-region data replication has motivated the
extension of RDMA from intra-datacenter networks to
wide-area networks (WANs), enabling high-throughput data
transfers across datacenters with low host CPU
overhead~\cite{carlx_bifrost2023,carlx_swing2023}.
However, the millisecond-scale RTTs of WAN links pose
significant challenges to conventional intra-datacenter
RDMA congestion control. For example, in
DCQCN~\cite{carlx_dcqcn2015}, when a packet is marked
at the WAN egress of the source datacenter interconnect
(DCI) switch, the marked packet must traverse the WAN
to reach the receiver, and the resulting congestion
notification must travel back before the sender can
adjust its transmission rate. During this interval,
traffic from multiple high-speed intra-datacenter links
may arrive at the WAN egress faster than the link can
transmit it, resulting in substantial queue buildup.
To mitigate this problem, recent studies leverage DCI
switches to shorten congestion feedback paths.
BiCC~\cite{carlx_bicc2024} establishes local control
loops at both the source and destination DCIs to
enable congestion responses within individual
datacenters. LSCC~\cite{carlx_lscc2024} adopts
link-segmented congestion control, using the forwarding
rate and queue occupancy at the destination DCI to
guide rate regulation at the source DCI. These approaches
improve congestion responsiveness over long-haul paths.

However, latency-sensitive mice flows and bandwidth-intensive
elephant flows often coexist in cross-datacenter RDMA
networks and compete for limited WAN bandwidth.
An analysis of the AliStorage workload~\cite{carlx_hpcc_workloads}
using the flow size thresholds defined in Section~\ref{sec:eva}
shows that mice flows account for 95.5\% of all flows.
Elephant flows make up 1.3\% of all flows but carry
50.3\% of the payload bytes.
Sustained transmissions from elephant flows can
therefore build up queues at the shared WAN egress.
Under first-in, first-out (FIFO) service, newly arriving
mice flows must wait for previously queued elephant-flow
packets to be transmitted. Given the long feedback
delays of cross-datacenter networks, mice flows may
experience substantial queueing delays before congestion
control takes effect. Although BiCC and LSCC improve
congestion responsiveness, their rate regulation mechanisms
alone do not determine how transmission opportunities
should be allocated among flows with different performance
requirements. Even an immediate reduction in sender rates
cannot change the service order of packets already queued,
leaving mice flows vulnerable to excessive tail latency.

\emph{How can cross-datacenter RDMA congestion control
reduce the tail latency of mice flows while sustaining
bulk transfers over the same WAN link?}
To address this question, we propose \textsc{CARL},
a flow-progress-aware coordinated congestion control
scheme for cross-datacenter RDMA.
Building on DCI-assisted congestion control,
\textsc{CARL} further coordinates how competing flows
share transmission opportunities and WAN admission
capacity according to their transmission progress.
The source and destination DCIs jointly regulate how
much traffic enters the WAN. Within this limit, the
source DCI allocates transmission opportunities according
to the needs of competing flows. A short request needs
prompt access to the WAN to minimize its flow completion
time (FCT), whereas a bulk transfer needs sustained
bandwidth to maintain high throughput. The source DCI
therefore uses observable flow progress to give the
initial data of each flow preferential service and
reserve space for such data in the WAN admission window,
while preserving transmission opportunities for ongoing
transfers. We refer to this joint use of flow progress
to guide packet scheduling and WAN admission as
\emph{differentiated congestion control}.
\textsc{CARL} aims to reduce the 99th-percentile (P99)
FCT of mice flows while limiting the increase in mean
elephant-flow FCT and maintaining high WAN link utilization.

Designing \textsc{CARL} presents three key challenges.
\emph{First}, how can differentiated service be provided without
prior knowledge of flow sizes? Some schedulers assign
priorities using partial flow-size information~\cite{carlx_qclimb2024,carlx_sadra2025}.
Yet a short request and the start of a bulk transfer
can look identical to the source DCI.
\textsc{CARL} therefore uses observed flow progress to
prioritize a bounded prefix of each flow.
\emph{Second}, how can mice-flow latency be reduced while
preserving sustained service for elephant flows?
Bursts of new flows can repeatedly delay ongoing
transfers if early data always take priority.
As early data accumulate, the source DCI shortens
the protected prefix for new flows and preserves
transmission opportunities for ongoing transfers.
\emph{Third}, how can differentiated WAN admission be achieved
under long feedback delays and destination buffer constraints?
A full window blocks even a high-priority packet at the
head of its queue. When downstream congestion or
Priority-based Flow Control (PFC) slows forwarding at
the destination DCI~\cite{carlx_lossless2024,carlx_rearchbuf2024},
packets in flight can further increase buffer pressure.
The two DCIs adjust the window based on destination
forwarding progress and buffer pressure, reserving
space for early data from new flows.

The main contributions of this paper are as follows.
\begin{itemize}
    \setlength{\itemsep}{2pt}
    \setlength{\parsep}{0pt}

    \item \textbf{Flow-progress-aware scheduling and near-source feedback.}
    We design a source DCI scheduler that uses flow progress
    and waiting time to select among eligible packets.
    If a flow has passed its initial phase and its queue
    remains above a congestion threshold, the source DCI
    signals the sender to reduce its rate.

    \item \textbf{Coordinated WAN admission across DCIs.}
    We use forwarding progress and buffer pressure at the
    destination DCI to adjust a shared admission window
    at the source DCI. Within this window, the source
    limits the space that later packets of ongoing flows
    can occupy, leaving room for the first packets of
    newly arriving flows.

    \item \textbf{Performance evaluation.}
    In NS3~\cite{carlx_ns3_2010} simulations with
    WebSearch~\cite{carlx_websearch} and
    AliStorage~\cite{carlx_hpcc_workloads}, \textsc{CARL}
    reduces mice-flow P99 FCT by up to 73.3\%, 29.7\%,
    and 35.0\% relative to DCQCN, BiCC, and LSCC,
    respectively. The largest observed increase in mean
    elephant-flow FCT is about 7\%. In every test,
    \textsc{CARL} achieves higher WAN link utilization and
    a lower PFC pause ratio than all three baselines.
\end{itemize}

The remainder of this paper is organized as follows.
Section~II presents the background, motivating
observations, and design challenges.
Section~III describes the design of \textsc{CARL}.
Section~IV reports the performance evaluation.
Section~V discusses related work.
Section~VI concludes the paper.

%% file: motivation.tex
\subsection{RDMA and Congestion Control}
\label{subsec:background-rdma}

Remote Direct Memory Access (RDMA) achieves low latency and
high throughput through kernel bypass and RNIC offloading
~\cite{carlx_azure2023}. RoCEv2 carries RDMA packets over
routable Ethernet and IP networks~\cite{carlx_dcqcn2015},
enabling cross-datacenter communication.
RoCEv2 commonly uses Priority-based Flow Control (PFC)
to support lossless transmission. Its port-priority pauses,
however, may affect unrelated flows, resulting in
head-of-line (HoL) blocking and congestion propagation
~\cite{carlx_lossless2024,carlx_fpfc2026}.

Existing RDMA congestion control can be viewed from
different feedback mechanisms. ECN-based schemes such as
DCQCN~\cite{carlx_dcqcn2015} regulate sender rates using
Explicit Congestion Notification (ECN) marks and
Congestion Notification Packets (CNPs).
Other approaches improve congestion detection and
feedback responsiveness
~\cite{carlx_tcd2023,carlx_poseidon2023}.
These mechanisms regulate traffic injection effectively
within datacenter fabrics, but their feedback latency
can increase when the control path traverses a WAN.
In addition, rate regulation and packet scheduling address
different aspects of congestion: one controls traffic
injection, while the other determines the service order
of queued packets.

\subsection{RDMA over Cross-Datacenter WANs}
\label{subsec:background-wan}

\begin{figure*}[!t]
    \centering
    \begin{minipage}[t]{\dimexpr(\textwidth-\columnsep)/2\relax}
        \centering
        \begin{minipage}[c][.43\linewidth][s]{\linewidth}
            \offinterlineskip
            \includegraphics[width=\linewidth,trim=0 310bp 0 0bp,clip]%
                {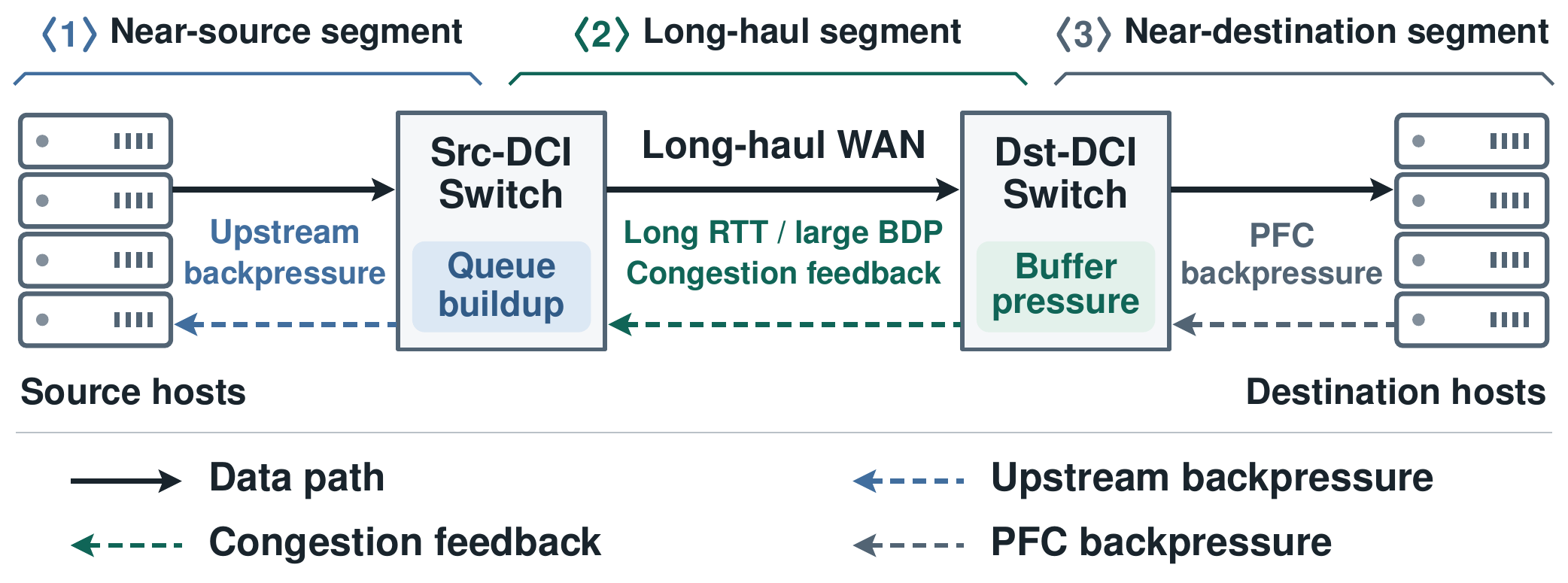}\par\vfill
            \includegraphics[width=\linewidth,trim=0 105bp 0 62bp,clip]%
                {carlx-fig/carlx-figCARLX_three_stage_control_final.pdf}\par\vfill
            \includegraphics[width=\linewidth,trim=0 0bp 0 267bp,clip]%
                {carlx-fig/carlx-figCARLX_three_stage_control_final.pdf}\par
        \end{minipage}
        \caption{Three segments of a cross-datacenter RDMA path.
        Solid arrows show the data path. Dashed arrows show
        congestion feedback and backpressure.}
        \label{fig:carlx-three-stage}
    \end{minipage}\hfill%
    \begin{minipage}[t]{\dimexpr(\textwidth-\columnsep)/2\relax}
        \centering
        \parbox[c][.43\linewidth][c]{\linewidth}{\centering
            \includegraphics[height=.43\linewidth]{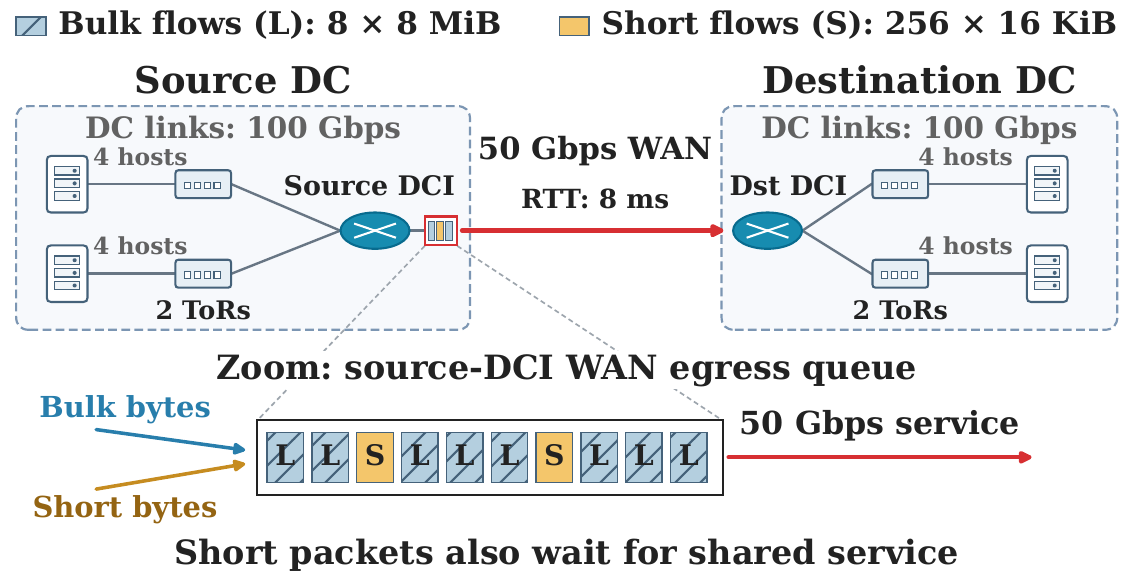}}
        \caption{Packets from bulk flows (L) and short flows (S)
        share the FIFO queue at the source DCI's WAN egress.}
        \label{fig:carlx-motivation-context}
    \end{minipage}\par
    \vspace{20pt}

    \newcommand{\carlFCTPanel}[2]{%
        \begin{minipage}[t]{.24\textwidth}
            \centering
            #1\par
            {\footnotesize #2\par}
        \end{minipage}}
    \carlFCTPanel{\includegraphics[trim=0 1.44bp 0 0,clip,width=\linewidth]{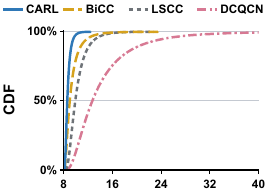}}{(a) CDF of mice-flow FCT (ms)}\hfill%
    \carlFCTPanel{\includegraphics[trim=0 1.44bp 0 0,clip,width=\linewidth]{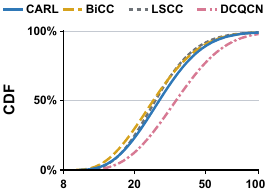}}{(b) CDF of elephant-flow FCT (ms)}\hfill%
    \carlFCTPanel{\hspace*{.076\linewidth}%
        \includegraphics[width=.884\linewidth]{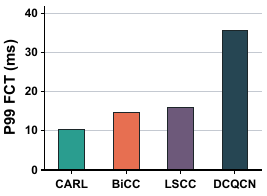}}{(c) Mice-flow P99 FCT}\hfill%
    \carlFCTPanel{\hspace*{.076\linewidth}%
        \includegraphics[width=.884\linewidth]{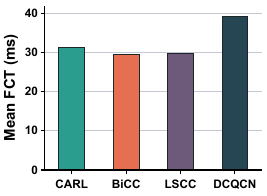}}{(d) Elephant-flow mean FCT}

    \caption{Flow completion times under WebSearch. In all four
    panels, the nominal payload arrival rate is 80\% of the
    WAN link capacity (L80), and the WAN RTT is 8~ms (800~km).}
    \label{fig:carlx-motivation-fct}
\end{figure*}

Cross-datacenter paths typically have longer RTTs and
larger bandwidth--delay products (BDPs) than
intra-datacenter paths~\cite{carlx_swing2023,carlx_bifrost2023}.
At the source datacenter interconnect (DCI) switch,
the combined capacity of the incoming links can exceed
that of the WAN egress. When traffic arrives faster
than the egress can transmit it, a queue can build up
before congestion feedback reaches the senders.
As in LSCC~\cite{carlx_lscc2024} and BiCC~\cite{carlx_bicc2024},
we divide the path into three segments
(Fig.~\ref{fig:carlx-three-stage}).

\noindent\textbf{1) Near-source segment.}
High-speed intra-DC links converge at the WAN egress.
Before remote feedback takes effect, bulk traffic can
build up in the source DCI queue, delaying newly arriving
mice flows and propagating backpressure to the source hosts.
Near-source feedback can limit further injection without
waiting for a WAN RTT.

\noindent\textbf{2) Long-haul segment.}
The long WAN RTT delays congestion feedback, and the
large BDP allows substantial traffic to remain in flight.
When destination service slows, previously admitted data
cannot be withdrawn. WAN admission must therefore balance
link utilization against the volume of outstanding data.

\noindent\textbf{3) Near-destination segment.}
WAN traffic may compete with local traffic at the destination.
Downstream congestion or PFC backpressure can reduce the
forwarding rate while WAN data continue to arrive, increasing
buffer pressure at the destination DCI.

BiCC~\cite{carlx_bicc2024} and LSCC~\cite{carlx_lscc2024}
improve congestion responsiveness through bilateral and
link-segmented control, respectively.
Although faster feedback enables senders to adjust their
transmission rates sooner, rate regulation alone cannot change
the service order of packets already queued at the source
DCI's WAN egress. At the destination DCI, packets already in
flight continue to arrive when downstream forwarding slows,
increasing buffer pressure.

\subsection{Motivation for Differentiated WAN Congestion Control}
\label{subsec:background-motivation}

Fig.~\ref{fig:carlx-motivation-context} illustrates contention
in the near-source segment of Fig.~\ref{fig:carlx-three-stage}.
In this example, eight elephant flows (L, 8~MiB each) and
256 mice flows (S, 16~KiB each) arrive over 100~Gbps
intra-DC links and share a 50~Gbps WAN link with an RTT
of 8~ms.

Under first-in, first-out (FIFO) service, each mice-flow
packet (S) in the inset must wait for all elephant-flow
packets (L) ahead of it. Faster
congestion feedback can slow subsequent arrivals, but
it cannot change the order of packets already queued.
Giving priority to a limited amount of data at the
start of each flow can shorten this wait for mice flows.
Both WebSearch and AliStorage contain a mix of short
and long transfers (Fig.~\ref{fig:carlx-workload-dist}).

Fig.~\ref{fig:carlx-motivation-fct} compares four schemes
under WebSearch at L80 and an 8-ms WAN RTT.
BiCC~\cite{carlx_bicc2024} uses local control loops at
both DCIs, while LSCC~\cite{carlx_lscc2024} uses the
destination DCI's forwarding rate and queue occupancy
to guide rate adjustments at the source.
Consider a short request that arrives just as a bulk
sender reduces its rate. Fewer packets may join the
queue behind the request, but the rate reduction alone
does not shorten the queue ahead of it.

\textsc{CARL} gives priority to a limited amount of
initial data from each flow. A short request can thus receive
priority throughout its transfer even when the source DCI
does not know its final size. The scheduler
also preserves transmission opportunities for continuing
transfers during bursts of new requests. Even a high-priority
packet must wait if earlier transfers occupy the entire
WAN admission window.
The source DCI therefore reserves part of the window
for initial data.

As Fig.~\ref{fig:carlx-motivation-fct}(a) and (c) show,
mice-flow P99 FCT is 14.80~ms with BiCC, 16.00~ms with
LSCC, and 35.60~ms with DCQCN. \textsc{CARL} reduces
it to 10.40~ms, a decrease of 29.7\%, 35.0\%, and
70.8\%, respectively. In Fig.~\ref{fig:carlx-motivation-fct}(b)
and (d), mean elephant-flow FCT with \textsc{CARL} is
31.43~ms, 6.2\% higher than with BiCC and 5.5\% higher
than with LSCC, but below DCQCN's 39.20~ms.

\subsection{Design Challenges}
\label{subsec:background-challenges}

Fig.~\ref{fig:carlx-motivation-fct}(c) and (d) show that
\textsc{CARL} reduces mice-flow tail latency relative to
BiCC and LSCC at the cost of a modest increase in mean
elephant-flow FCT. The key design question is how to
shorten the wait for a new request without repeatedly
deferring the same ongoing transfers.

\noindent\textbf{Challenge 1: How much of each flow
should receive priority?}
The first packets of a bulk transfer can look identical
to those of a short request because the source DCI
generally does not know the final flow size at arrival.
Protecting too few bytes
may leave the last packets of a short request waiting
behind bulk traffic. Protecting too many allows bulk
transfers to occupy much of the protected queue.
\textsc{CARL} therefore uses observed flow progress to
distinguish initial data from subsequent data. As the
protected queue grows, the source DCI shortens the
protected prefix assigned to each new flow. The prefix
of a flow already in progress stays fixed.

\noindent\textbf{Challenge 2: Which eligible packet
should go next?}
A burst of new requests can delay ongoing transfers
if protected packets always go first. Even within the
protected queue, repeated arrivals can keep an older
request waiting. Among eligible protected packets,
\textsc{CARL} normally favors the flow that has made
the least progress. Once a head packet's eligible
waiting time reaches a threshold, the longest-waiting
such packet takes precedence. When both classes can
send, the scheduler also sets aside transmission
opportunities for continuing flows and shares them
among these flows in turn. If only one class is
eligible, it can use the available WAN capacity.

\noindent\textbf{Challenge 3: How much data should the source DCI
admit into the WAN?}
When downstream congestion or PFC slows forwarding at
the destination DCI, packets already in flight continue
to arrive. Releasing window space on arrival would
allow the source to admit more data while those packets
still occupy the destination buffer. \textsc{CARL}
therefore releases space only after the destination DCI
confirms departure. A window that is too small, however,
can leave the WAN idle while the source waits for
feedback. The source DCI therefore adjusts the shared
window in response to destination buffer pressure and
reserves part of it for early data.

To reduce mice-flow P99 FCT while limiting the increase
in mean elephant-flow FCT observed relative to BiCC and
LSCC (Fig.~\ref{fig:carlx-motivation-fct}(c) and (d)),
\textsc{CARL} gives priority only to the initial bytes
of each flow. Even at the head of its queue, a short
request must wait if the WAN admission window is full.
Conversely, reserving window space does little if the
request remains queued behind bulk traffic.
Section~\ref{sec:design} describes how \textsc{CARL}
uses flow progress to coordinate scheduling and admission
while preserving service for ongoing transfers.

%% file: design.tex
\textsc{CARL} addresses the challenges in
Section~\ref{subsec:background-challenges} through three
coupled decisions: which data to protect (Challenge~1),
in what order to serve competing packets (Challenge~2),
and how much data to admit into the WAN (Challenge~3).
These decisions are realized by three cooperating control loops.

\subsection{CARL Architecture}
\label{subsec:system-overview}

\begin{figure}[!t]
    \centering
    \includegraphics[width=\columnwidth,keepaspectratio]
    {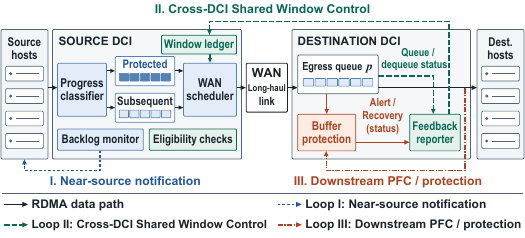}\par\nointerlineskip
    \makeatletter
    \long\def\@makecaption#1#2{%
        \nointerlineskip
\vskip 4pt
        \hbox to\hsize{\hfil\normalfont\footnotesize
            {#1.}\nobreakspace\nobreakspace #2\hfil}%
    }
    \makeatother
    \caption{\textsc{CARL} system architecture.}
    \label{fig:carlx_overview}
\end{figure}

\textsc{CARL} adopts the segmented DCI-assisted control
framework of BiCC and LSCC~\cite{carlx_bicc2024,carlx_lscc2024}.
Within this framework, its scheduling and admission mechanisms
coordinate differentiated service for cross-datacenter mice
and elephant flows. As shown in Fig.~\ref{fig:carlx_overview},
Loop~1 addresses Challenges~1 and~2 through adaptive bounded
prefix protection and waiting-aware WAN arbitration,
complemented by near-source feedback. Loops~2 and~3 jointly
address Challenge~3: Loop~2 maintains a per-egress shared
window with protected-data reservation, while Loop~3 adjusts
that window according to destination forwarding and buffer
conditions. The three loops operate concurrently.

Loop~1 assigns a protected prefix at flow arrival and
selects packets at WAN service opportunities subject to PFC,
QP ordering, and the admission constraints of Loop~2.
Confirmed destination departures release occupied window
space, while Loop~3 adapts the shared limit to destination
conditions; persistent source backlog can additionally
trigger near-source feedback.

\subsection{Source-DCI Scheduling and Fast Feedback (Loop 1)}
\label{subsec:source-control}
\label{subsec:loop1}

A new RDMA request may arrive while a bulk transfer already
occupies the WAN egress. The source DCI sees how far each
flow has progressed, but it may not know how much data
remain. It uses the payload offset to decide which packets
receive early service and eligible waiting time to decide
when an older packet should go first.

\subsubsection{Adaptive Bounded Prefix Protection}
\label{subsec:prefix}

When the first packet of flow \(i\) arrives, the source DCI
sets a payload boundary \(P_i\). It places each packet whose
starting payload offset \(s_i\) is below \(P_i\) in the flow's
protected queue (\(\mathrm{pro}\)). A packet starting at or
beyond \(P_i\) enters its subsequent queue (\(\mathrm{sub}\)).
This rule requires no advance knowledge of the flow
size~\cite{carlx_pias2015}. For example, a packet that
straddles \(P_i\) stays in the protected queue because
its first byte precedes the boundary.

A large fixed prefix can intensify contention
among protected packets, while a small fixed prefix may
provide insufficient protection for short flows under light
contention. The source DCI therefore adapts the prefix of
each new flow to the current protected-class wire-byte backlog
\(Q_{\mathrm{pro}}^{\mathrm{src}}\):
\begin{equation}
    P_i=\max\left\{L_{\mathrm{pay}},\,
        \left\lfloor
        P_{\max}\frac{[c_WT_h-Q_{\mathrm{pro}}^{\mathrm{src}}]^+}
                         {c_WT_h}
        \right\rfloor\right\}.
    \label{eq:prefix-update}
\end{equation}
Here, \(L_{\mathrm{pay}}\) is the maximum packet payload,
\(P_{\max}\ge L_{\mathrm{pay}}\) is the maximum prefix,
\(c_W\) is the WAN rate in bytes/s, and
\([x]^+\) denotes the positive part of \(x\).
We reuse the positive host rate-update interval \(T_h\) as
the local control timescale. The product \(c_WT_h\)
represents the nominal WAN serialization budget over
that interval, rather than a guaranteed service volume.

For fixed settings and an unpaused WAN, the prefix is
nonincreasing in the protected backlog and satisfies
\(L_{\mathrm{pay}}\le P_i\le P_{\max}\).
If the relevant source WAN transmission is paused,
the minimum prefix \(L_{\mathrm{pay}}\) is assigned instead.
The assigned boundary is fixed for the lifetime of the flow,
so changes in queue pressure affect newly arriving flows
without reclassifying existing packets.
For non-overlapping payload segments of at most \(L_{\mathrm{pay}}\)
bytes, packet-boundary classification limits each flow's
unique protected payload to less than \(P_i+L_{\mathrm{pay}}\).
Retransmitted packets retain their original class.
This classification identifies which data receive protection,
but does not determine the service order of competing packets.

\subsubsection{Waiting-Aware WAN Arbitration}
\label{subsec:scheduling}

The scheduler considers only the head packet of each
per-flow class queue. A head is eligible if PFC permits
transmission, all earlier packets of the same QP have
been sent, and the packet fits the window for its class
(Section~\ref{subsec:loop2}). In particular, the first
subsequent packet cannot overtake an unsent protected packet
of the same QP. Let \(w\) denote a head's cumulative eligible
waiting time. The clock runs while the packet waits for
service tokens and stops whenever the head is ineligible.

\textbf{Within-class scheduling.}
Since protected traffic includes prefixes of both short and
long flows, FIFO service may leave newly arriving early data
behind previously queued packets. Among protected heads, the
scheduler therefore normally selects the smallest payload
offset. However, repeated arrivals with smaller offsets can
postpone older heads, motivating the use of aging. Once a head's eligible waiting
time reaches the positive threshold \(\tau_{\mathrm{age}}\), it takes precedence
over non-aged heads; the longest-waiting aged head is
selected first. Remaining ties are resolved by payload offset
and flow identifier.
Beyond the protected prefix, the main concern shifts from
favoring early data to sharing service among continuing
transfers. For subsequent traffic, deficit round robin
(DRR)~\cite{carlx_drr1996} uses
the maximum packet wire length \(M_{\mathrm{wire}}\) as its quantum.
A visit adds one quantum, transmitted wire bytes are deducted
from the deficit, and the cursor advances when the next head
is ineligible or exceeds the remaining deficit.
Empty queues reset their deficits. Temporarily ineligible
queues retain their deficits but receive no additional
quantum until eligible. A DRR visit resumes from the
current cursor and does not accrue a second quantum
before the previous visit has ended.

\textbf{Inter-class arbitration.}
Within-class scheduling identifies candidates but does not
decide which class receives the next WAN opportunity.
Always favoring the protected candidate may postpone
continuing transfers under repeated new-flow arrivals.
To retain service opportunities for subsequent traffic,
\textsc{CARL} uses a fixed target fraction \(\phi\), strictly between zero and unity,
of WAN service during contention.
A byte-valued token balance \(z\), initially zero, is updated
while at least one subsequent head is eligible:
\begin{equation}
    z\leftarrow
    \min\{M_{\mathrm{wire}},\,z+\phi c_W\Delta t\}.
    \label{eq:token}
\end{equation}
Here, \(\Delta t\) counts time with eligible subsequent traffic.
The bucket capacity is \(M_{\mathrm{wire}}\) bytes, the wire-byte
allowance of one maximum-sized packet. This packet-scale cap
bounds accumulated token bursts, while \(\phi c_W\) sets the
replenishment rate. Eligibility changes and service events
account for each elapsed interval exactly once.

At each WAN transmission opportunity, the source DCI
compares the token balance with the wire length of the
subsequent packet selected by DRR. If both classes are
eligible and the tokens cover that packet, it goes first.
Otherwise, the protected packet goes first. If only one
class is eligible, the scheduler serves it immediately.
Thus an elephant flow can use the entire available link
when no protected packet is eligible, even if \(z=0\).

The source deducts the wire length of each subsequent
packet it actually sends, clipping \(z\) at zero. It also
commits the DRR deficit and cursor changes only on that
transmission. Serving a protected packet leaves the DRR state unchanged.
The target \(\phi\) governs service when both classes can send.
A paused or window-blocked packet cannot claim service
through tokens.

\subsubsection{Near-Source Fast Feedback}

Scheduling changes the order of packets already at the
source DCI. If a host continues to inject data faster than
the WAN can serve its flow, the queue can keep growing
until congestion feedback returns. The source DCI can
notify that host locally.

Let \(q_i^{\mathrm{src}}\) be the wire bytes queued for flow \(i\)
and \(g_i\) its largest observed payload start offset.
The DCI sends at most one notification per flow per
interval \(T_h\). It requires both a persistent backlog
(\(q_i^{\mathrm{src}}>K_{\mathrm{flow}}\)) and progress beyond
the maximum protected prefix (\(g_i\ge P_{\max}\)) throughout
the interval. A brief burst from a new flow therefore does
not trigger a rate reduction. The host processes this signal
as a congestion notification packet (CNP) using the same
per-flow state, aggregation rules, and rate-update timers
as for end-to-end feedback~\cite{carlx_dcqcn2015}.

Algorithm~\ref{alg:source-arbitration} runs at the source DCI
on each arrival, timer expiry, feedback report, or change in
WAN service or eligibility. The DCI first accounts for the
elapsed time using the heads that were eligible during that
interval. It then applies the event and resets \(z\) if no
subsequent head remains eligible. A report can reopen the
window for a waiting packet, but the packet consumes window
space only when it enters the WAN. We write \(u\) and \(v\)
for the protected and subsequent candidates, respectively,
and use \(\varnothing\) when a class has no eligible head.

\begin{algorithm}[!htbp]
\caption{CARL Source-DCI Scheduling and Feedback}
\label{alg:source-arbitration}
\footnotesize
\algrenewcommand\algorithmicindent{1.2em}
\begin{algorithmic}[1]
\Require Source event, per-flow queues, tokens \(z\), and windows \(B_p\)
\Ensure Updated state, local notifications, and at most one WAN packet
\State Update eligible waiting times and replenish \(z\) by \eqref{eq:token}
\If{a packet of flow \(i\) arrives}
    \State For a new flow, set \(P_i\) by \eqref{eq:prefix-update} or to \(L_{\mathrm{pay}}\) if paused
    \State Enqueue the packet in \(\mathrm{pro}\) if \(s_i<P_i\), otherwise in \(\mathrm{sub}\)
\EndIf
\If{a local interval \(T_h\) ends}
    \State Notify the host of each flow \(i\) once if \(q_i^{\mathrm{src}}>K_{\mathrm{flow}}\) and
    \Statex \hspace{\algorithmicindent}\(g_i\ge P_{\max}\) held throughout the interval
\EndIf
\If{a valid report for egress \(p\) arrives}
    \State Update \(F_p\) from confirmed departures by \eqref{eq:ledger}
    \State Adjust \(B_p\) as specified in Section~\ref{subsec:loop3}
\EndIf
\State Check PFC, QP order, \eqref{eq:admission} for all heads, and \eqref{eq:sub-window} for subsequent heads
\State Reset \(z\) if no subsequent head is eligible
\State \textbf{if} no WAN service is due or no head is eligible \textbf{then return}
\State Let \(u\) be the eligible protected head with smallest \(s_i\)
\State If any has \(w\ge\tau_{\mathrm{age}}\), replace \(u\) with the one having largest \(w\)
\State Select the next eligible subsequent head \(v\) in DRR order
\If{\(v\ne\varnothing\) and \((u=\varnothing\) or \(z\ge L^{\mathrm{wire}}(v))\)}
    \State Send \(v\), update the DRR state, and set \(z\gets[z-L^{\mathrm{wire}}(v)]^+\)
\Else
    \State Send \(u\)
\EndIf
\State Add the transmitted wire bytes to \(X_{p,k}\) in \eqref{eq:ledger}
\end{algorithmic}
\end{algorithm}

\subsection{Cross-DCI Shared Window Control (Loop 2)}
\label{subsec:loop2}

Loop~1 determines the service order of eligible packets,
but a favorable service order cannot compensate for exhausted
admission space. Outstanding bulk traffic may prevent early
data from entering the WAN regardless of their scheduling
priority. As the first component of the response to
Challenge~3, Loop~2 therefore maintains a shared
transmission window \(B_p\), in wire bytes, for both classes
toward destination egress \(p\), reserving admission space for
protected data within the aggregate limit. Space is released
only on confirmed physical departure from the destination
DCI, so both in-flight packets and destination backlog
remain charged to the window.

\textbf{Byte accounting.}
To enforce the shared limit while retaining class-specific
admission opportunities, the source must track how much data
each class has admitted and how much has been confirmed as
departed from the destination.
For egress \(p\) and class \(k\in\{\mathrm{pro},\mathrm{sub}\}\),
let \(X_{p,k}\) be cumulative physical wire bytes admitted
into the WAN and \(\tilde Y_{p,k}\) the corresponding
cumulative physical wire bytes dequeued at the destination
and confirmed by the latest valid report.
The outstanding byte volume is
\begin{equation}
\begin{aligned}
    F_{p,k}&=X_{p,k}-\tilde Y_{p,k},\\
    F_p&=F_{p,\mathrm{pro}}+F_{p,\mathrm{sub}}.
\end{aligned}
    \label{eq:ledger}
\end{equation}
This volume includes data in flight, destination backlog,
and departures awaiting confirmation.
Each physical WAN transmission, including a retransmission,
is charged to its corresponding class.
Each corresponding physical departure is accounted for once
upon confirmation. Both DCIs use the same egress, class, and wire-length
attribution; local-only traffic is excluded from the ledger.

The accounting applies to the lossless path modeled in
the simulation, where admitted packets eventually reach
the destination accounting point.
Reports carry a sequence number, sampling timestamp,
and cumulative departure counters by class.
The source accepts only newer reports with monotone
counters no greater than the corresponding admitted
volumes. In this way, repeated or stale reports cannot
free the same window space twice.
Loss recovery for a packet discarded before the accounting
point is outside this lossless window-control procedure.

\textbf{Shared-window sizing.}
Once outstanding bytes can be accounted for, the nominal
window must be large enough to sustain service while awaiting
departure feedback and retain space for protected data.
Let \(R\) be the WAN RTT, \(T_f\) the cross-DCI reporting
interval, and \(c_p^*=\min(c_W,c_p)\) the nominal path
rate, where \(c_p\) is the destination egress rate.
All rates in byte-accounting expressions use bytes/s.
A nominal protected reservation
\begin{equation*}
    B_p^{\mathrm{rsv}}=
    \lceil P_{\max}/L_{\mathrm{pay}}\rceil M_{\mathrm{wire}}
\end{equation*}
reserves window space on the scale of one maximum-prefix flow
under regular full-sized segmentation.
To avoid idling the WAN while waiting for nominal departure
feedback, the base window size is
\begin{equation}
    B_p^{\mathrm{base}}=
    \left\lceil c_p^*(R+T_f)\right\rceil
    +B_p^{\mathrm{rsv}}+M_{\mathrm{wire}}.
    \label{eq:base-credit}
\end{equation}
The first term covers the nominal feedback-loop volume,
the second reserves space for protected data, and the last
accounts for packet granularity.
The current window size \(B_p\) is initialized to \(B_p^{\mathrm{base}}\)
and subsequently adjusted by Loop~3.

\textbf{Window-based admission.}
Given the outstanding volumes and current window size,
admission must first respect the aggregate limit.
A packet of wire length \(L^{\mathrm{wire}}\) can enter the WAN
only if
\begin{equation}
    F_p+L^{\mathrm{wire}}\le B_p.
    \label{eq:admission}
\end{equation}
Admission and the corresponding increase of \(X_{p,k}\)
are performed together.
The aggregate check alone, however, permits continuing
traffic to occupy all available space. To retain admission
opportunities for early data, the protected reservation is
limited by the current window size:
\begin{equation*}
    b_{p,\mathrm{pro}}=
    \min\bigl\{B_p^{\mathrm{rsv}},\,
        [B_p-M_{\mathrm{wire}}]^+\bigr\}.
\end{equation*}
Whenever the current window can accommodate a maximum-sized
packet, this cap leaves at least one such packet's worth
of window space outside the reservation. In addition to \eqref{eq:admission},
a subsequent-class packet must satisfy
\begin{equation}
    F_{p,\mathrm{sub}}+
    \max\{F_{p,\mathrm{pro}},b_{p,\mathrm{pro}}\}
    +L^{\mathrm{wire}}\le B_p.
    \label{eq:sub-window}
\end{equation}
Protected packets use the shared-window check directly.
Thus, the admission limit for subsequent data follows the
current window size without a separate window controller.
The reservation cannot override the aggregate admission
constraint. In particular, previously outstanding bytes
may temporarily prevent either class from transmitting
after the window contracts.

\textbf{Coordination of admission and scheduling.}
The window reservation retains admission opportunities for
early-flow data, whereas service tokens arbitrate among
packets that are already eligible. Both operate within the
shared-window limit: a reservation cannot admit a packet
when the aggregate check fails. This coupling extends differentiation from local queue
selection to WAN admission without an independent
subsequent-class window controller. However, the admission
opportunities of both classes still depend on the current
window size. Since downstream forwarding capacity can change,
Loop~3 adjusts this shared limit according to destination
conditions.

\begin{figure}[!htb]
    \centering
    \includegraphics[width=0.85\columnwidth]{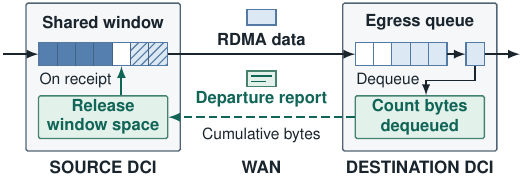}%
    \caption{Loop~2 shared-window admission. The hatched region
    reserves space for early data. The source DCI releases
    window space only after a valid report confirms that the
    corresponding bytes have left the destination DCI.}
    \label{fig:carlx-loop2-window}
\end{figure}

Fig.~\ref{fig:carlx-loop2-window} illustrates this shared-window
admission and the return of space through destination feedback.

\subsection{Destination-Side Buffer Protection (Loop 3)}
\label{subsec:loop3}

The remaining part of Challenge~3 is to determine when
and by how much the shared window maintained by Loop~2
should change. A nominal window can become too permissive
when downstream forwarding slows, and admitted data continue
to arrive during feedback delay. Loop~3 therefore combines
destination queue and PFC observations with forwarding
progress to determine when admission should contract, how
far it should contract, and when it can recover.

\subsubsection{Buffer-Aware Congestion Detection}

Before determining how far to reduce admission, Loop~3
must detect congestion early enough for the source to respond.
Waiting until safe buffer space is exhausted would leave
no room for previously admitted WAN data that continue to
arrive during the control reaction interval.
Let \(S_p^{\mathrm{alloc}}\) denote the effective buffer allocation
for WAN-originated traffic toward egress \(p\), including
its reserved PFC headroom \(H_p^{\mathrm{PFC}}\).
Let \(K_p^{\mathrm{XOFF}}\) be the effective queue budget at which
the relevant PFC pause would be triggered. The usable
WAN queue budget is
\begin{equation*}
    Q_p^{\mathrm{safe}}=
    \Bigl[\min\bigl\{S_p^{\mathrm{alloc}}-H_p^{\mathrm{PFC}},\,
        K_p^{\mathrm{XOFF}}\bigr\}\Bigr]^+.
\end{equation*}
Both inputs must account for competing occupancy and the
shared-buffer allocation policy; neither represents the
entire DCI buffer by default. Queue lengths, headroom,
thresholds, and arrival volumes are expressed in a
consistent wire-byte accounting convention.

Let \(T_{\mathrm{react}}\) bound the interval from the onset
of congestion pressure to the arrival of the last packet
released before the source tightens admission.
The reaction bound includes destination observation,
feedback delivery, source processing, and forward-path
propagation. Additional processing, queueing, and serialization
delays must also be covered by this bound.
Given the usable queue budget and this reaction bound,
the high threshold must leave room for arrivals before
tighter admission takes effect at the destination. A separate
low threshold provides hysteresis for recovery. The destination
derives these thresholds as
\begin{equation}
\begin{aligned}
    Q_{H,p}
    &=Q_p^{\mathrm{safe}}-\lceil c_WT_{\mathrm{react}}\rceil-M_{\mathrm{wire}},\\
    Q_{L,p}
    &=[Q_{H,p}-\lceil c_p^*T_f\rceil]^+.
\end{aligned}
    \label{eq:safety-condition}
\end{equation}
The high threshold leaves room for arrivals during
the reaction interval, while the lower threshold provides
hysteresis for window recovery.
The allocation and reaction bound are chosen so that
the high threshold is positive. In a shared buffer,
the budget must remain valid for the reaction interval;
an instantaneous allocation that can shrink arbitrarily
during that interval is insufficient. These thresholds
provide a headroom-sizing rule for admission control.

\subsubsection{Feedback-Driven Window Adjustment}

A rising queue calls for a prompt response, whereas a
single low queue sample gives little evidence that congestion
has cleared. The destination DCI therefore reports an
upward crossing of \(Q_{H,p}\) or a new relevant PFC pause
immediately. It also sends a periodic report every \(T_f\).
Only the periodic report can confirm that the queue stayed
at or below \(Q_{L,p}\) with no relevant pause throughout
the interval.

The destination estimates the downstream service rate
from bytes that leave egress \(p\). If the queue empties
between samples, the observed departure rate may reflect
limited demand even if the link rate stays constant.

Let \(t_{\mathrm{cur}}\) and
\(t_{\mathrm{prev}}\) denote the current and preceding periodic
sampling times. The cumulative wire bytes forwarded
by egress \(p\) are \(Y_p=Y_{p,\mathrm{pro}}+Y_{p,\mathrm{sub}}\). 
If the queue stays nonempty throughout the sampling
interval, the destination DCI estimates the service rate~as
\begin{equation}
    \widehat c_p=\min\left\{c_p^*,
    \frac{Y_p(t_{\mathrm{cur}})-Y_p(t_{\mathrm{prev}})}{t_{\mathrm{cur}}-t_{\mathrm{prev}}}\right\}.
    \label{eq:service-estimate}
\end{equation}
The destination initializes \(\widehat c_p\) to \(c_p^*\)
and updates it only for a continuously backlogged periodic
interval. An urgent report uses the latest estimate without
moving either sampling boundary. During a full pause the
destination reports zero service but retains the periodic
estimate for future reports.

Algorithm~\ref{alg:window-feedback} distinguishes an immediate
warning from evidence that the window can grow again.
Each report carries both class counters, so the next report
can confirm departures even if an earlier report is lost.
The destination records queue and pause events throughout
each interval. For instance, if a brief pause ends before
the next sample, the periodic report still rules out
recovery for that interval. An urgent report does not
restart the sampling interval.

\begin{algorithm}[!htb]
\caption{CARL Feedback at the Destination DCI}
\label{alg:window-feedback}
\footnotesize
\algrenewcommand\algorithmicindent{1.2em}
\begin{algorithmic}[1]
\Require Egress \(p\), queue \(Q_p\), PFC state, and sampling interval \(T_f\)
\Ensure Cumulative departures \(Y_{p,k}\) and feedback to the source DCI
\If{a class-\(k\) packet leaves egress \(p\)}
    \State \(Y_{p,k}\gets Y_{p,k}+L^{\mathrm{wire}}\)
\EndIf
\If{a periodic interval \(T_f\) ends}
    \If{the queue stayed nonempty throughout \(T_f\)}
        \State Estimate \(\widehat c_p\) from departures using \eqref{eq:service-estimate}
    \EndIf
    \State Save the sample time and \(Y_p\) for the next interval
    \State Set the recovery flag if and only if \(Q_p\le Q_{L,p}\) throughout \(T_f\)
    \Statex \hspace{\algorithmicindent}and no relevant PFC pause was active during \(T_f\)
    \State Include this flag in the periodic report
\EndIf
\If{\(Q_p\) crosses \(Q_{H,p}\) from below or a new pause starts}
    \State Prepare an urgent report without a recovery flag
\EndIf
\ForAll{reports due at this event}
\State Include \(Y_{p,\mathrm{pro}}\), \(Y_{p,\mathrm{sub}}\), \(Q_p\), and the current PFC state
\State Report zero service if fully paused, otherwise \(\widehat c_p\)
\State Attach the sample time and the next sequence number
\State Send the report to the source DCI
\EndFor
\end{algorithmic}
\end{algorithm}

\textbf{Processing a report at the source.}
The source first checks the sequence number and departure
counters as described in Section~\ref{subsec:loop2}. It
discards invalid reports. For an accepted report, it sets
\(\tilde Y_{p,k}\) to the reported \(Y_{p,k}\) for each class
and recomputes \(F_p\) using \eqref{eq:ledger}.
More packets may have reached the destination since the
sample was taken. The source therefore subtracts
\(c_W\delta_p\) bytes of arrivals over the report age
\(\delta_p\), allowing one additional maximum-sized packet.
The remaining buffer allowance is
\begin{equation}
    h_p=\left[Q_p^{\mathrm{safe}}-Q_p
    -c_W\delta_p-M_{\mathrm{wire}}\right]^+.
    \label{eq:free-buffer}
\end{equation}
Let \(A_p=\min\{h_p,B_p^{\mathrm{rsv}}+M_{\mathrm{wire}}\}\)
denote the bounded buffer allowance.
After accounting for confirmed departures, the source
can combine the estimated forwarding volume with the bounded
buffer allowance to determine an admissible outstanding
volume under pressure. To tighten admission further when
the destination remains backlogged, the pressure-based
window subtracts the backlog above the low threshold:
\begin{equation}
    B_p^{\mathrm{pres}}=
    \bigl[\lceil\widehat c_p(R+T_f)\rceil+A_p-[Q_p-Q_{L,p}]^+\bigr]^+.
    \label{eq:eff-credit}
\end{equation}

The source applies the following rules in order. A full
pause or \(h_p=0\) closes the window (\(B_p=0\)).

Otherwise, if \(Q_p\ge Q_{H,p}\) or a relevant PFC pause
is active, the source sets
\(B_p\gets\min\{B_p,B_p^{\mathrm{pres}}\}\).
Both urgent and periodic reports can trigger these reductions.

The source increases the window only when neither reduction
applies and a new periodic report confirms a complete
low-queue, pause-free interval. It adds
\(\sigma_p=\lceil c_p^*T_f\rceil\) bytes, up to
\(B_p^{\mathrm{base}}\), at most once per interval.
In all other cases \(B_p\) stays unchanged. A smaller
window affects only new admissions. If outstanding bytes
already exceed the new limit, both classes wait until
confirmed departures or window recovery make room for
another packet.

\FloatBarrier

%% file: evaluation.tex
We evaluate \textsc{CARL} through 
NS3~\cite{carlx_ns3_2010} simulations
using the WebSearch and AliStorage workloads
against DCQCN, BiCC, and LSCC.
The results show that \textsc{CARL} reduces both
mean and tail mice-flow completion times across
varying WAN RTTs and offered loads.
It also exhibits low sensitivity of mean mice-flow
FCT to increasing offered load, while maintaining
high WAN wire utilization, low PFC pause ratios,
and competitive elephant-flow performance.

\subsection{Simulation Setup}
\label{subsec:carlx-eval-setup}
\begingroup
\setlength{\parindent}{0pt}
\setlength{\parskip}{4pt plus 1pt minus 0.5pt}
\textbf{Topology.}
We use two datacenters connected by a single WAN link,
as in prior studies of cross-datacenter RDMA~\cite{carlx_bicc2024,carlx_lscc2024}.
Each datacenter has one DCI switch and two ToR switches.
We retain BiCC's four hosts per ToR and 100~Gbps
intra-datacenter links~\cite{carlx_bicc2024}, but connect
the ToRs directly to the DCI switch. This gives 16 hosts,
six switches, and 21 links. The two 100~Gbps ToR uplinks
at the source feed a single 50~Gbps WAN egress, a
\(4{:}1\) ratio of aggregate uplink capacity to WAN capacity.
This compact topology lets flows from different racks
compete at the same WAN egress without introducing
additional aggregation tiers.
We set the one-way propagation delay to
\(5~\mu\mathrm{s/km}\)~\cite{carlx_itu_g114,carlx_lscc2024},
which gives WAN RTTs of 2--10~ms for inter-datacenter
distances of 200--1000~km.
For each workload, we vary the offered load by scaling
the intervals between successive flow arrivals without
changing individual flow sizes.

\textbf{Simulation Parameters.}
We enable PFC with dynamic thresholds in both datacenters,
as in HPCC~\cite{carlx_hpcc2019}. Each ToR has 16~MiB
of shared buffer and each DCI switch has 1~GiB.
We provision deeper buffers at the DCIs to reserve PFC
headroom for packets in flight. For scale, the WAN
bandwidth--delay product reaches 62.5~MB at 50~Gbps
and 10~ms RTT.
Within each scenario, all schemes use the same topology,
link settings, buffers, and flow trace, including arrival
times, payload sizes, and endpoint pairs. Each scheme
retains its own congestion-control parameters.

\textbf{Workloads.}
We use WebSearch~\cite{carlx_websearch} and AliStorage~\cite{carlx_hpcc_workloads}, whose flow-size
characteristics are shown in Fig.~\ref{fig:carlx-workload-dist}.
The flow-count CDF indicates that AliStorage has a
higher proportion of smaller flows, whereas the
byte-weighted CDF shows that larger flows account for
a greater share of traffic volume in WebSearch.
Based on the final payload size $S$, excluding
protocol headers, we classify flows into three
categories: mice flows ($S<100~\mathrm{KiB}$),
medium flows
($100~\mathrm{KiB}\leq S\leq1~\mathrm{MiB}$),
and elephant flows ($S>1~\mathrm{MiB}$).
These categories are used for performance reporting,
whereas \textsc{CARL} makes online scheduling
decisions based on observable payload progress
and bounded prefix protection, without requiring
prior knowledge of final flow sizes.

\begin{figure}[!tb]
    \centering
    \subfloat[Flow-count CDF]{%
        \includegraphics[width=0.485\linewidth,keepaspectratio]
            {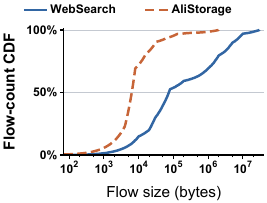}}\hfill
    \subfloat[Byte-weighted CDF]{%
        \includegraphics[width=0.485\linewidth,keepaspectratio]
            {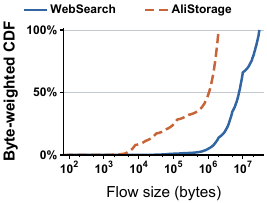}}
   \caption{Flow-size distributions of WebSearch and AliStorage.}
    \label{fig:carlx-workload-dist}
\end{figure}

\textbf{Baselines.}
We compare \textsc{CARL} with three representative
RDMA congestion control schemes, covering both
conventional intra-datacenter congestion control
and recent cross-datacenter solutions.

\textit{1) DCQCN}~\cite{carlx_dcqcn2015}
is a widely deployed end-to-end congestion control
scheme originally designed for intra-datacenter
RoCEv2 networks. It relies on ECN marking at
switches and receiver-generated congestion
notification packets (CNPs) to regulate sender
transmission rates. We include DCQCN to evaluate
the performance of conventional end-to-end
congestion control under long WAN feedback delays.

\textit{2) BiCC}~\cite{carlx_bicc2024}
is a bilateral congestion control scheme designed
for cross-datacenter RDMA. It augments conventional
end-to-end congestion control with near-source
and near-destination control loops. The source
DCI provides local congestion feedback, which
senders combine with end-to-end feedback to
adjust their transmission rates. The destination
DCI employs per-destination forwarding windows
to limit outstanding traffic toward receivers
and uses virtual output queues (VOQs) to mitigate
head-of-line blocking.

\textit{3) LSCC}~\cite{carlx_lscc2024}
adopts link-segmented congestion control for
cross-datacenter RDMA. The destination DCI
periodically computes a feedback rate based on
its forwarding rate and ingress queue occupancy,
accounting for previous rate adjustments that
have yet to take effect. The source DCI uses
this feedback rate as the service rate of a
pseudo-queue and generates direct CNPs to
regulate sender rates, thereby alleviating
buffer pressure associated with large WAN
bandwidth-delay products.
\begin{figure}[!tb]
  \centering
      \subfloat[WebSearch]{%
        \includegraphics[width=0.485\linewidth,keepaspectratio]
            {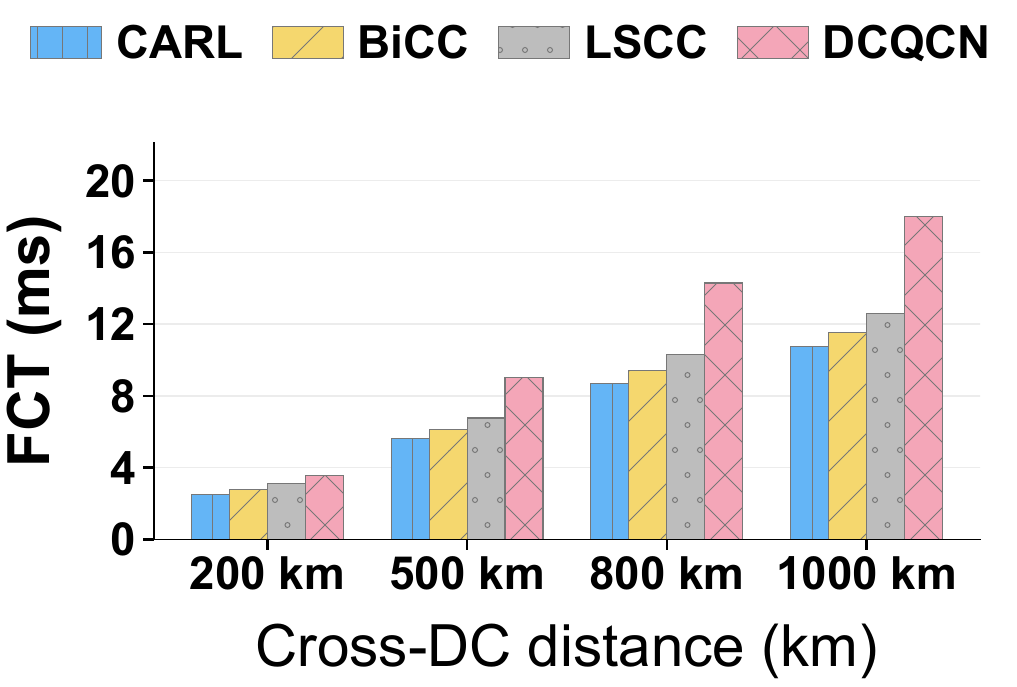}}%
    \hfill
    \subfloat[AliStorage]{%
        \includegraphics[width=0.485\linewidth,keepaspectratio]
            {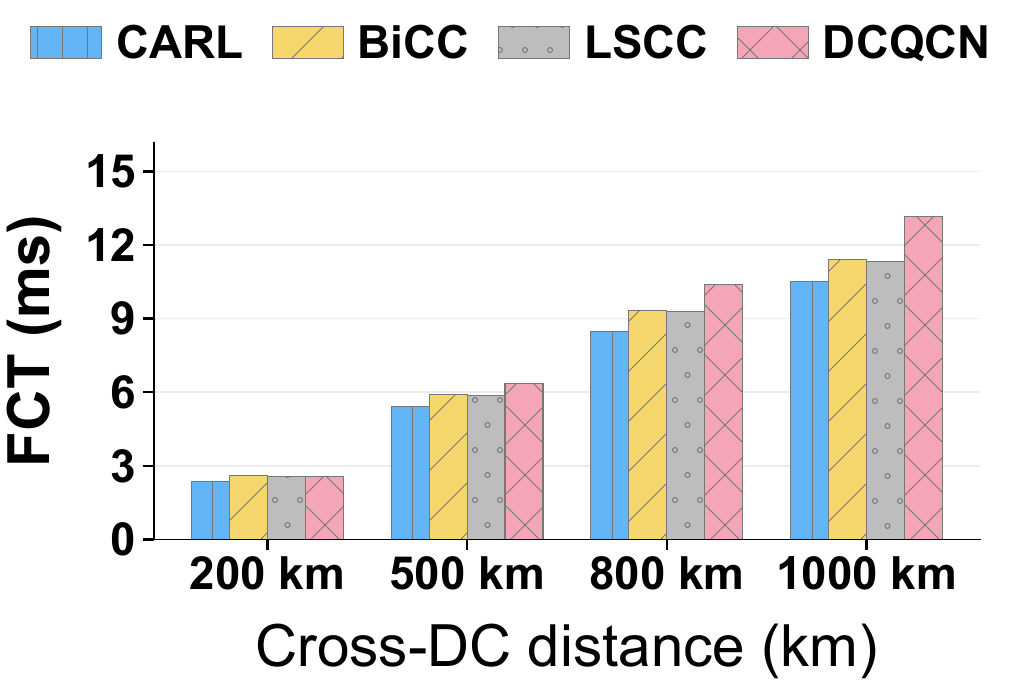}}%
  \caption{Mean mice-flow FCT under varying
  inter-datacenter distances at nominal
  offered load L80.}
  \label{fig:carlx-rtt-small-mean}
\end{figure}

\textbf{Metrics.}
We evaluate five performance metrics:
mean and 99th-percentile (P99) mice-flow
completion time (FCT), mean elephant-flow FCT,
WAN wire utilization, and PFC pause ratio.
Mean and P99 mice-flow FCT characterize average
and tail latency, respectively, while mean
elephant-flow FCT reflects bulk-transfer performance.
Nominal offered load is defined as the payload
arrival rate relative to WAN link capacity over
the traffic-arrival interval.
WAN wire utilization is measured as the sum of
actual WAN packet serialization times divided by
the active transmission interval, from the first
WAN packet transmission to the end of the last
transmission.
Unlike nominal offered load, this metric includes
packet serialization overhead and uses each
scheme's own active transmission interval.
PFC pause ratio characterizes the extent of
transmission suspension caused by PFC.
\par
\endgroup
\subsection{Impact of WAN RTT}
\label{subsec:carlx-eval-distance}

We first investigate the impact of long-haul
propagation and congestion-feedback delays
by increasing the inter-datacenter distance
from 200 to 1000~km at nominal offered load L80.

\textbf{Mice-flow latency.}
As shown in Fig.~\ref{fig:carlx-rtt-small-mean},
mean mice-flow FCT increases with inter-datacenter
distance across all schemes.
\textsc{CARL} consistently achieves the lowest
mean FCT for both workloads, and its absolute
latency advantage over DCQCN increases with distance.
At 1000~km, \textsc{CARL} achieves mean mice-flow
FCTs of approximately 10.74~ms and 10.52~ms for
WebSearch and AliStorage, respectively,
reducing those of DCQCN by approximately
40.3\% and 20.0\%.
Compared with BiCC and LSCC, the mean FCT
reductions range from approximately 6.9\%
to 14.6\% across the two workloads.

\begin{figure}[!tb]
  \centering
      \subfloat[WebSearch]{%
        \includegraphics[width=0.485\linewidth,keepaspectratio]
            {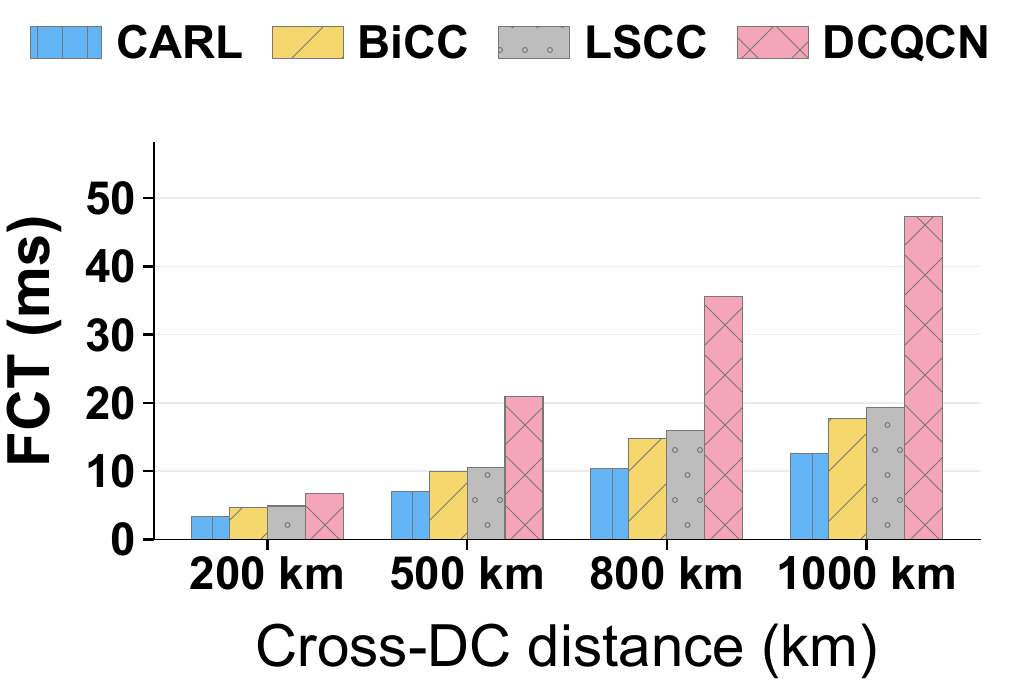}}%
    \hfill
    \subfloat[AliStorage]{%
        \includegraphics[width=0.485\linewidth,keepaspectratio]
            {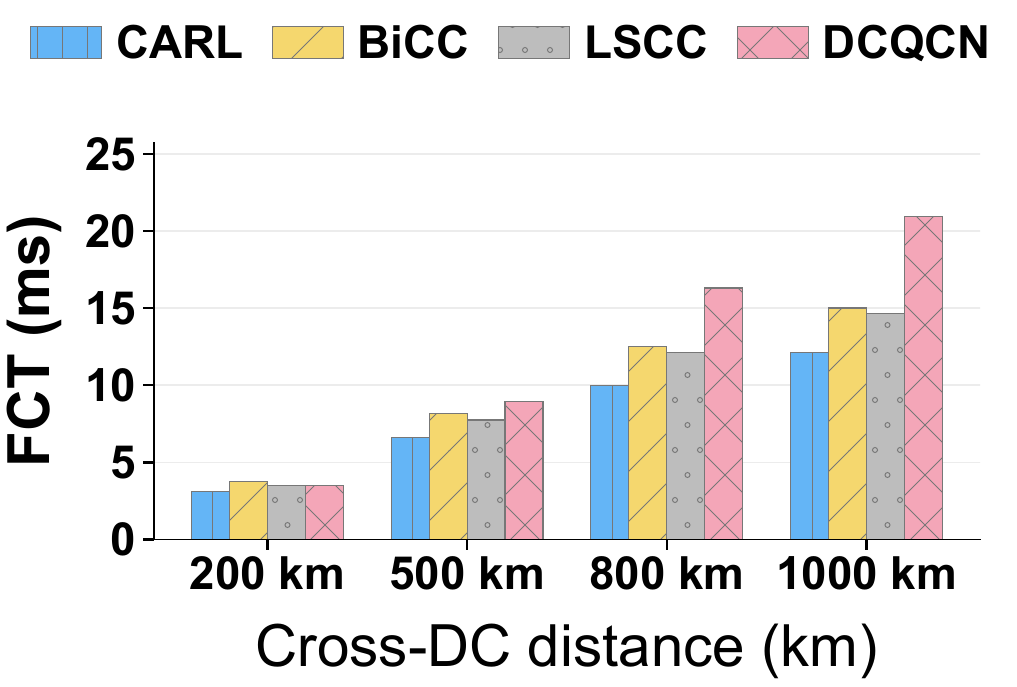}}%
  \caption{P99 mice-flow FCT under varying
  inter-datacenter distances at nominal
  offered load L80.}
  \label{fig:carlx-rtt-small-p99}
\end{figure}

The latency benefits are more pronounced at
the tail, as shown in
Fig.~\ref{fig:carlx-rtt-small-p99}.
At 1000~km, \textsc{CARL} achieves a WebSearch
mice-flow P99 FCT of 12.61~ms, compared with
17.72~ms, 19.32~ms, and 47.27~ms for BiCC,
LSCC, and DCQCN, respectively, corresponding
to reductions of 28.8\%, 34.7\%, and 73.3\%.
For AliStorage, its P99 FCT is 12.14~ms,
representing reductions of 19.1\%, 17.0\%,
and 42.0\% relative to the same baselines.
At 1000~km under WebSearch, these reductions
correspond to absolute P99 latency savings of
5.11~ms, 6.71~ms, and 34.66~ms over BiCC,
LSCC, and DCQCN, respectively.
The absolute savings capture the practical latency
benefit in addition to the relative improvements.
At the same distance, the P99 FCT of \textsc{CARL}
is approximately 1.87~ms and 1.62~ms above its
mean mice-flow FCT for WebSearch and AliStorage,
respectively.
These small gaps indicate that the tail latency
remains close to the average latency even at
the longest evaluated WAN RTT.

Unlike schemes that rely primarily on rate
regulation, \textsc{CARL} also controls the
service order of competing packets at the
source-DCI WAN egress.
Eligible early-flow data can receive preferential
service locally without waiting for remote
rate feedback.
Meanwhile, near-source feedback regulates traffic
injection, and the shared transmission window coordinates
WAN admission with destination forwarding progress.
This combination addresses both delayed congestion
feedback and mixed-flow contention, consistent
with the persistent mean and tail latency
advantages observed at longer distances.

\begin{figure}[!tb]
  \centering
      \subfloat[WebSearch]{%
        \includegraphics[width=0.485\linewidth,keepaspectratio]
            {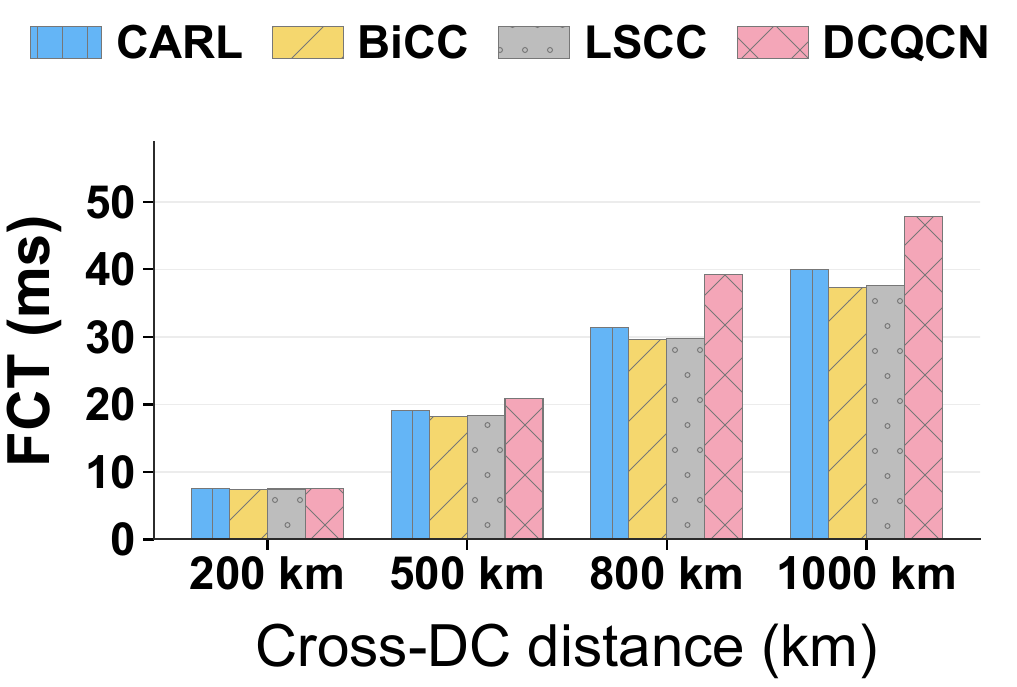}}%
    \hfill
    \subfloat[AliStorage]{%
        \includegraphics[width=0.485\linewidth,keepaspectratio]
            {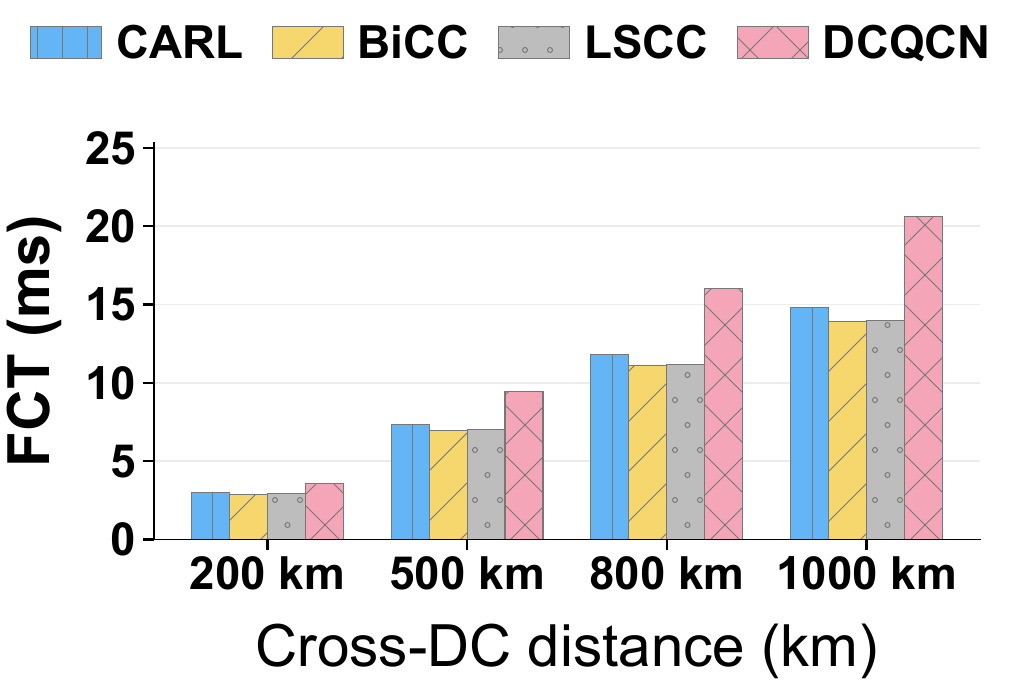}}%
  \caption{Mean elephant-flow FCT under varying
  inter-datacenter distances at nominal
  offered load L80.}
  \label{fig:carlx-rtt-large-mean}
\end{figure}

\textbf{Elephant-flow performance.}
Fig.~\ref{fig:carlx-rtt-large-mean} shows that
mean elephant-flow FCT increases with WAN RTT
across the evaluated schemes.
At 1000~km, \textsc{CARL} achieves mean elephant-flow
FCTs of approximately 40.0~ms and 14.8~ms for
WebSearch and AliStorage, respectively, about 16\%
and 28\% lower than DCQCN but about 6--7\% higher
than BiCC and LSCC.
This trade-off is consistent with preferential service
for early-flow data: subsequent-service tokens and
DRR retain service opportunities for bulk transfers,
although such transfers may yield some WAN service
to protected traffic.

\begin{figure}[!tb]
  \centering
      \subfloat[WebSearch]{%
        \includegraphics[width=0.485\linewidth,keepaspectratio]
            {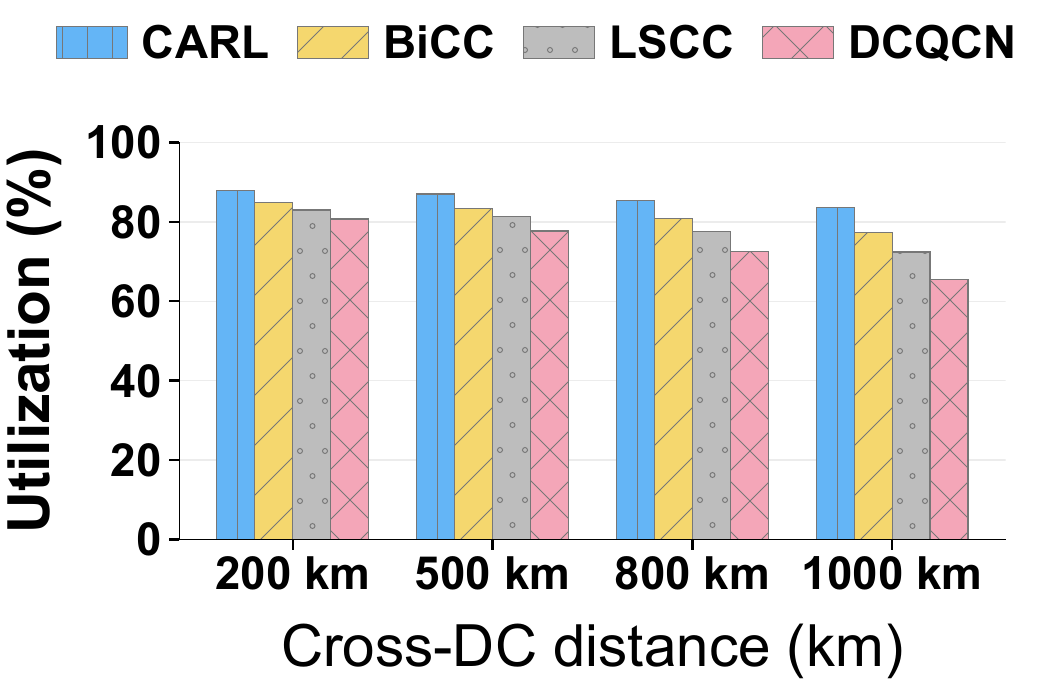}}%
    \hfill
    \subfloat[AliStorage]{%
        \includegraphics[width=0.485\linewidth,keepaspectratio]
            {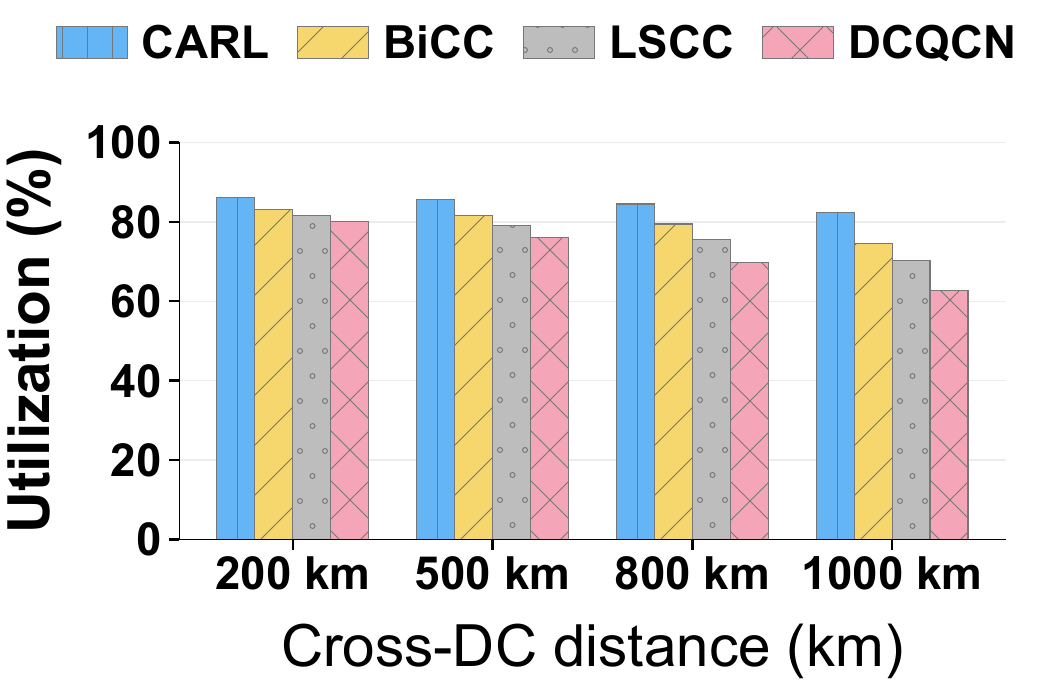}}%
  \caption{WAN wire utilization under varying
  inter-datacenter distances at nominal
  offered load L80.}
  \label{fig:carlx-rtt-util}
\end{figure}

\textbf{WAN utilization and PFC.}
Fig.~\ref{fig:carlx-rtt-util} shows that
\textsc{CARL} maintains high WAN wire utilization
as the inter-datacenter distance increases.
At 1000~km, its utilization reaches 83.54\%
and 82.40\% for WebSearch and AliStorage,
respectively, exceeding DCQCN by 17.99 and
19.73 percentage points.

\begin{figure}[!tb]
  \centering
      \subfloat[WebSearch]{%
        \includegraphics[width=0.485\linewidth,keepaspectratio]
            {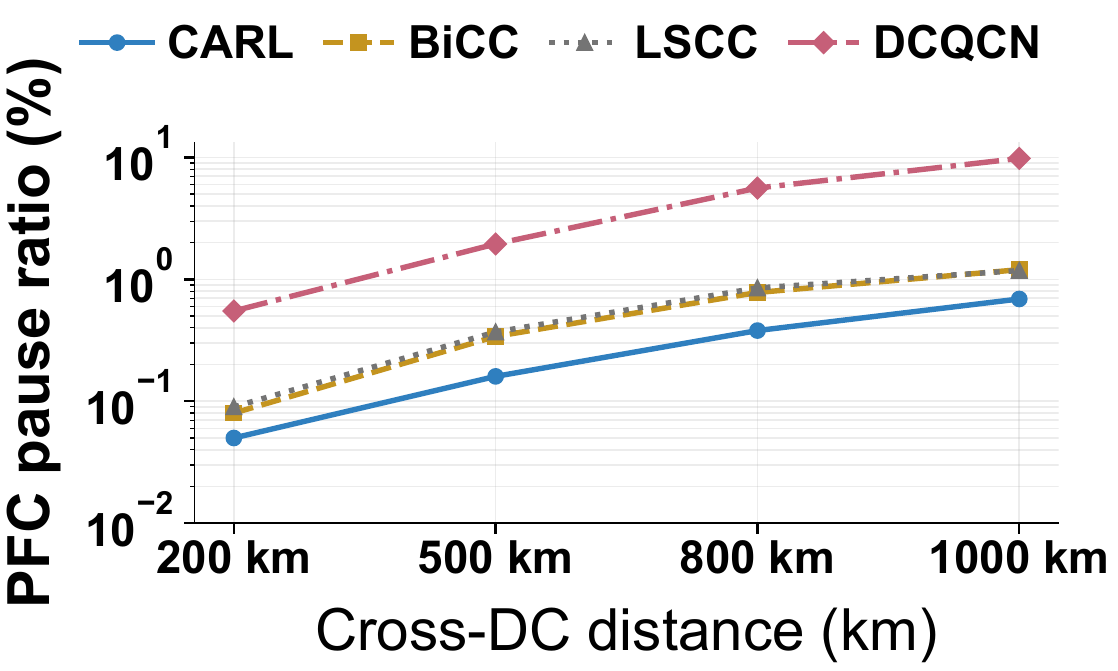}}%
    \hfill
    \subfloat[AliStorage]{%
        \includegraphics[width=0.485\linewidth,keepaspectratio]
            {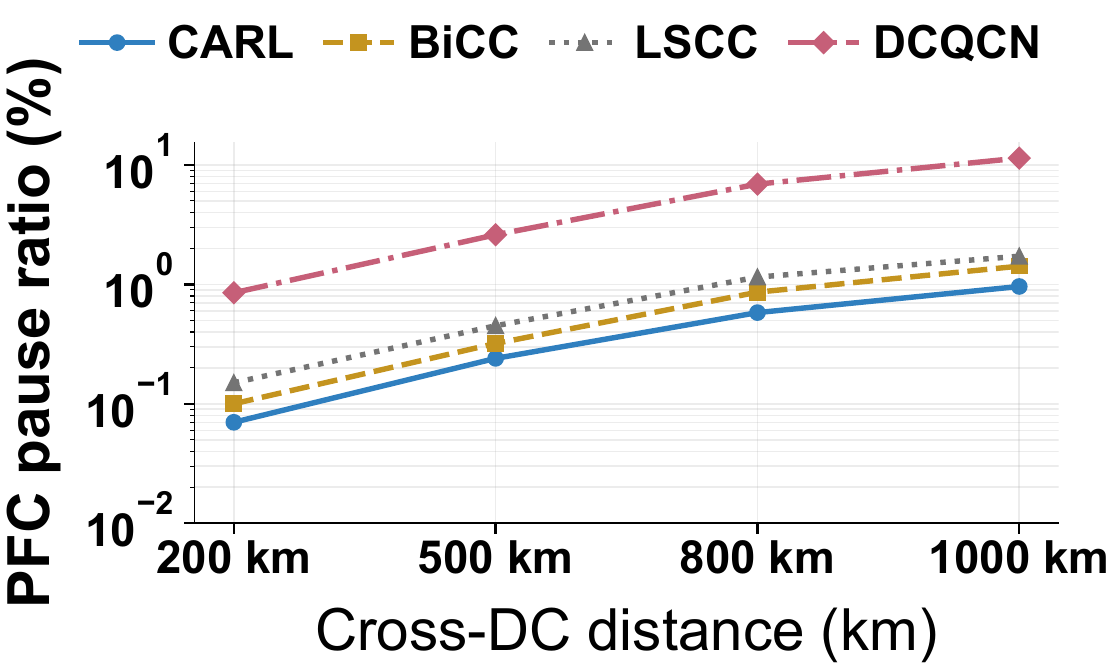}}%
  \caption{PFC pause ratio under varying
  inter-datacenter distances at nominal
  offered load L80 (log scale).}
  \label{fig:carlx-rtt-pfc}
\end{figure}

As shown in Fig.~\ref{fig:carlx-rtt-pfc},
PFC pause ratios increase with inter-datacenter
distance.
At 1000~km, the pause ratios of \textsc{CARL}
are approximately 0.69\% and 0.96\% for WebSearch
and AliStorage, compared with 9.8\% and 11.4\%
under DCQCN, respectively.
The base transmission window accounts for the nominal
feedback-loop volume, helping avoid idle WAN periods
while awaiting departure reports. Destination-driven
window adjustment limits new admissions under congestion,
which can alleviate buffer pressure and pause-related
transmission interruptions. These mechanisms are consistent
with the high utilization and low pause ratios observed
even at the longest evaluated WAN RTT.

\subsection{Impact of Offered Load}
\label{subsec:carlx-eval-load}

We next investigate the effectiveness of
differentiated WAN service under increasing
mixed-flow contention by varying the nominal
offered load from L50 to L80 at a fixed
WAN RTT of 8~ms.

\begin{figure}[!tb]
  \centering
      \subfloat[WebSearch]{%
        \includegraphics[width=0.485\linewidth,keepaspectratio]
            {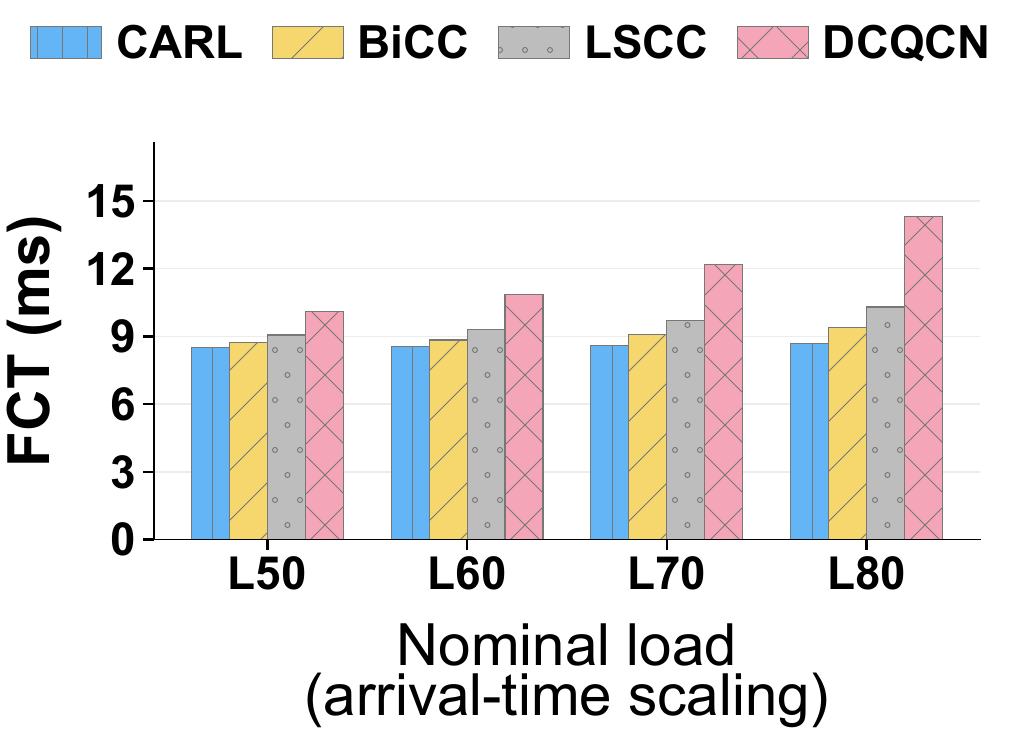}}%
    \hfill
    \subfloat[AliStorage]{%
        \includegraphics[width=0.485\linewidth,keepaspectratio]
            {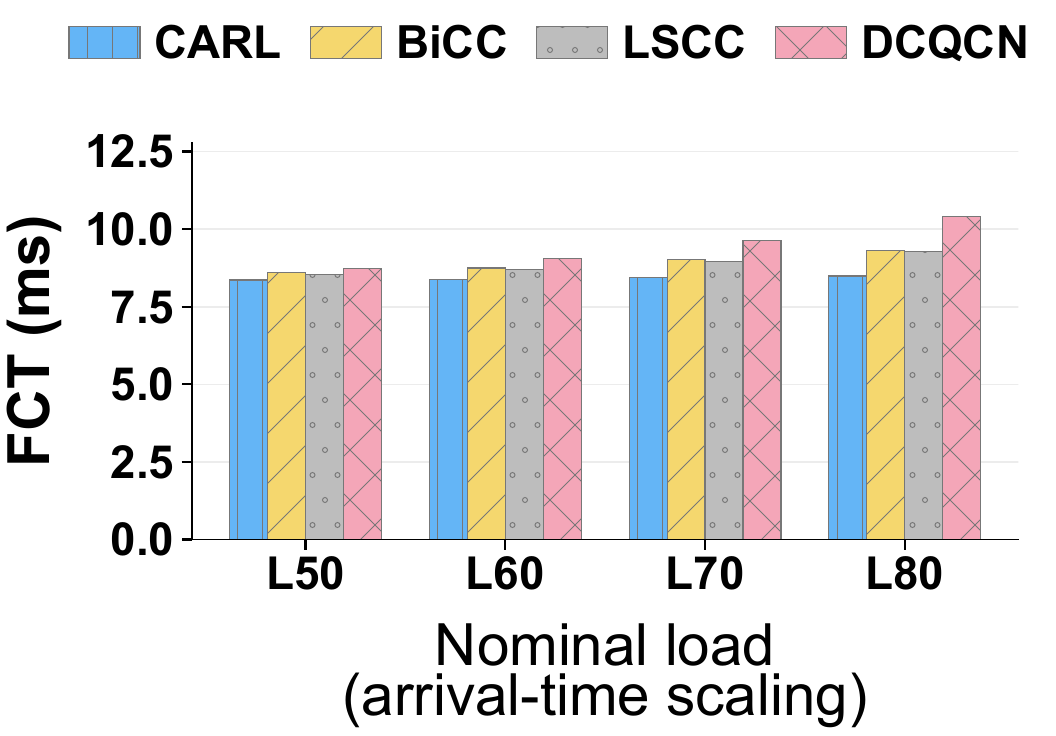}}%
  \caption{Mean mice-flow FCT under varying
  offered loads at an 8-ms WAN RTT.}
  \label{fig:carlx-load-small-mean}
\end{figure}

\begin{figure*}[!t]
  \centering
  \begin{minipage}[t]{\columnwidth}
\centering
      \subfloat[WebSearch]{%
        \begin{minipage}[b][28mm][b]{0.485\linewidth}%
            \centering
            \includegraphics[width=\linewidth,height=28mm,keepaspectratio]
                {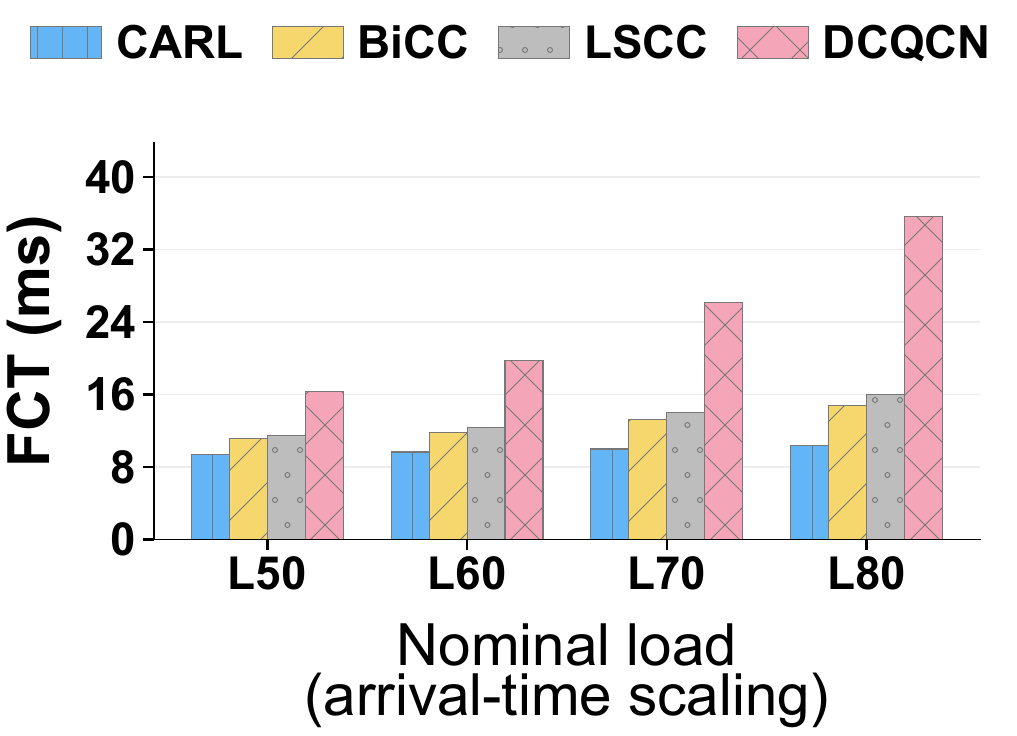}%
        \end{minipage}}%
    \hfill
    \subfloat[AliStorage]{%
        \begin{minipage}[b][28mm][b]{0.485\linewidth}%
            \centering
            \includegraphics[width=\linewidth,height=28mm,keepaspectratio]
                {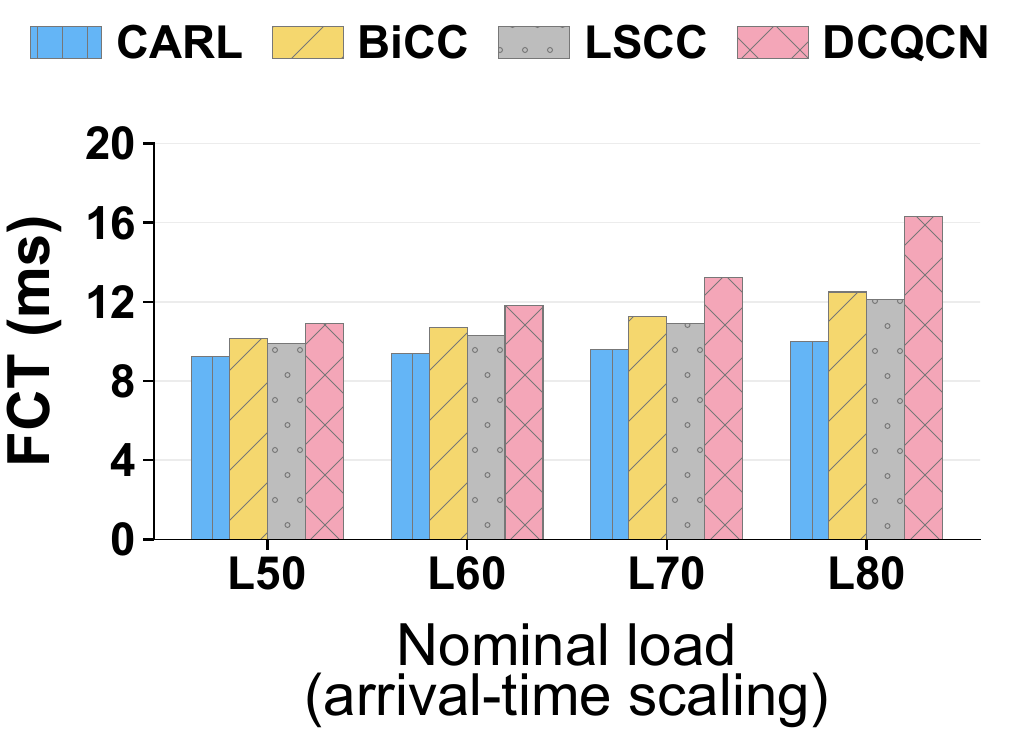}%
        \end{minipage}}%
  \caption{P99 mice-flow FCT under varying
  offered loads at an 8-ms WAN RTT.}
  \label{fig:carlx-load-small-p99}
    \vspace{8pt}
\centering
      \subfloat[WebSearch]{%
        \begin{minipage}[b][28mm][b]{0.485\linewidth}%
            \centering
            \includegraphics[width=\linewidth,height=28mm,keepaspectratio]
                {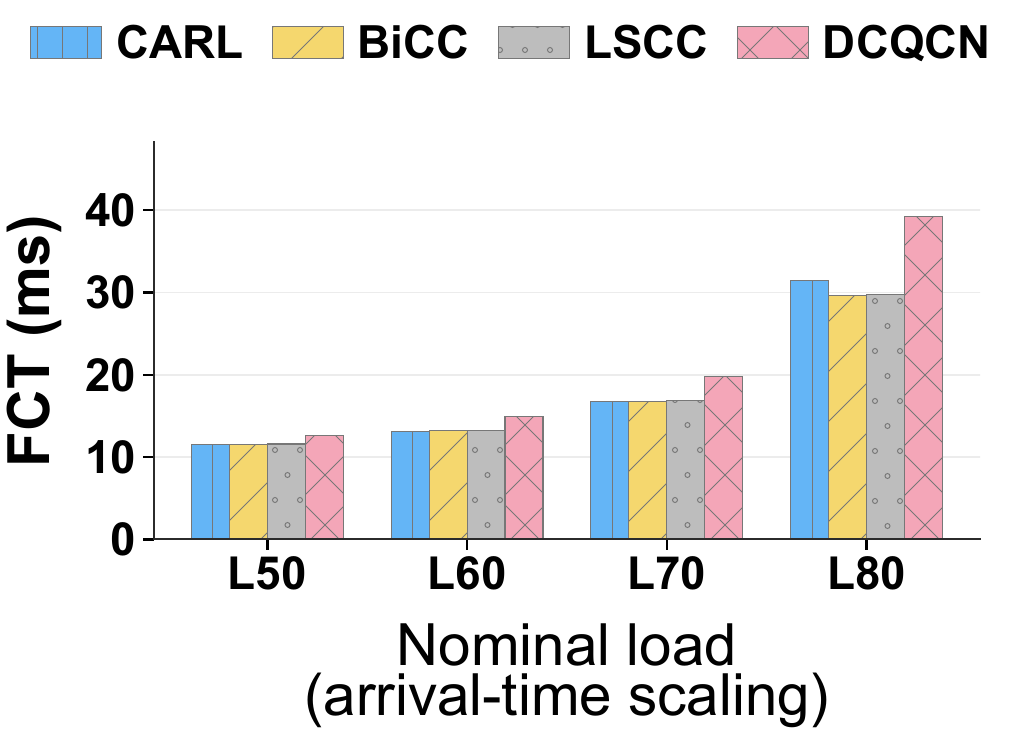}%
        \end{minipage}}%
    \hfill
    \subfloat[AliStorage]{%
        \begin{minipage}[b][28mm][b]{0.485\linewidth}%
            \centering
            \includegraphics[width=\linewidth,height=28mm,keepaspectratio]
                {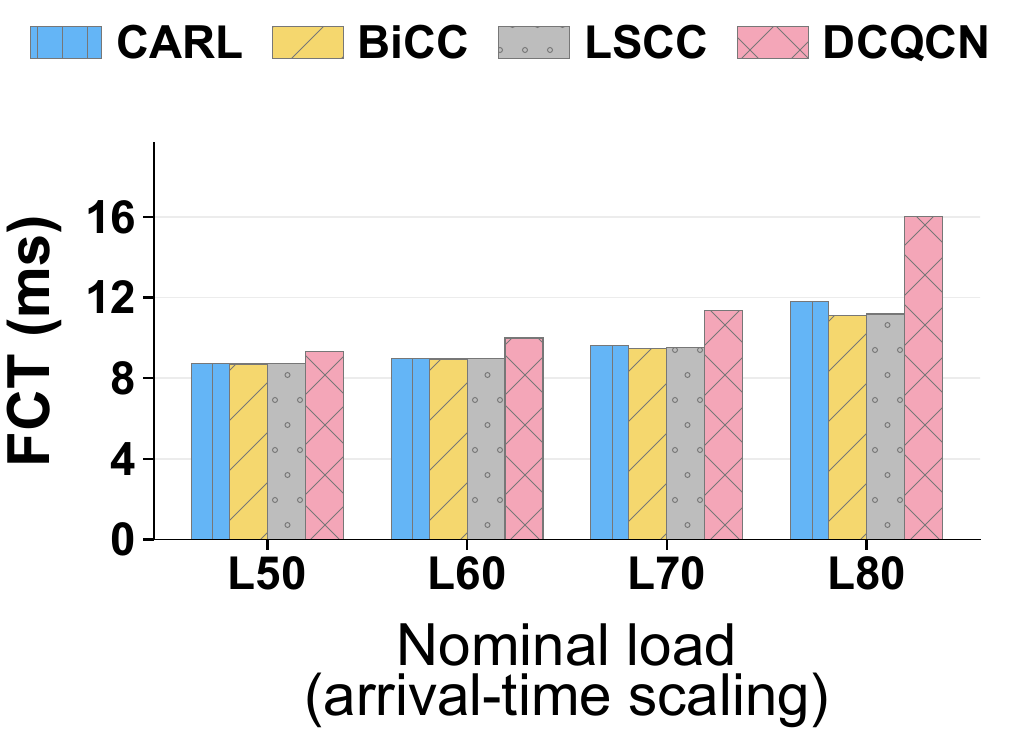}%
        \end{minipage}}%
  \caption{Mean elephant-flow FCT under varying
  offered loads at an 8-ms WAN RTT.}
  \label{fig:carlx-load-large-mean}
  \end{minipage}\hfill
  \begin{minipage}[t]{\columnwidth}
\centering
      \subfloat[WebSearch]{%
        \begin{minipage}[b][28mm][b]{0.485\linewidth}%
            \centering
            \includegraphics[width=\linewidth,height=28mm,keepaspectratio]
                {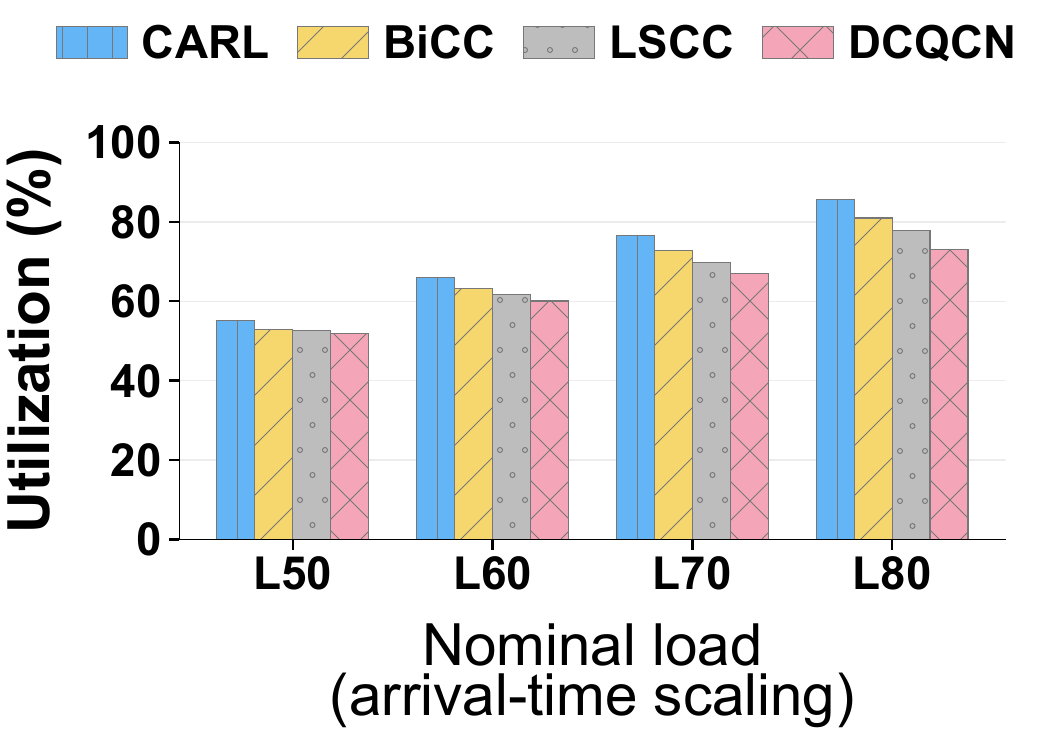}%
        \end{minipage}}%
    \hfill
    \subfloat[AliStorage]{%
        \begin{minipage}[b][28mm][b]{0.485\linewidth}%
            \centering
            \includegraphics[width=\linewidth,height=28mm,keepaspectratio]
                {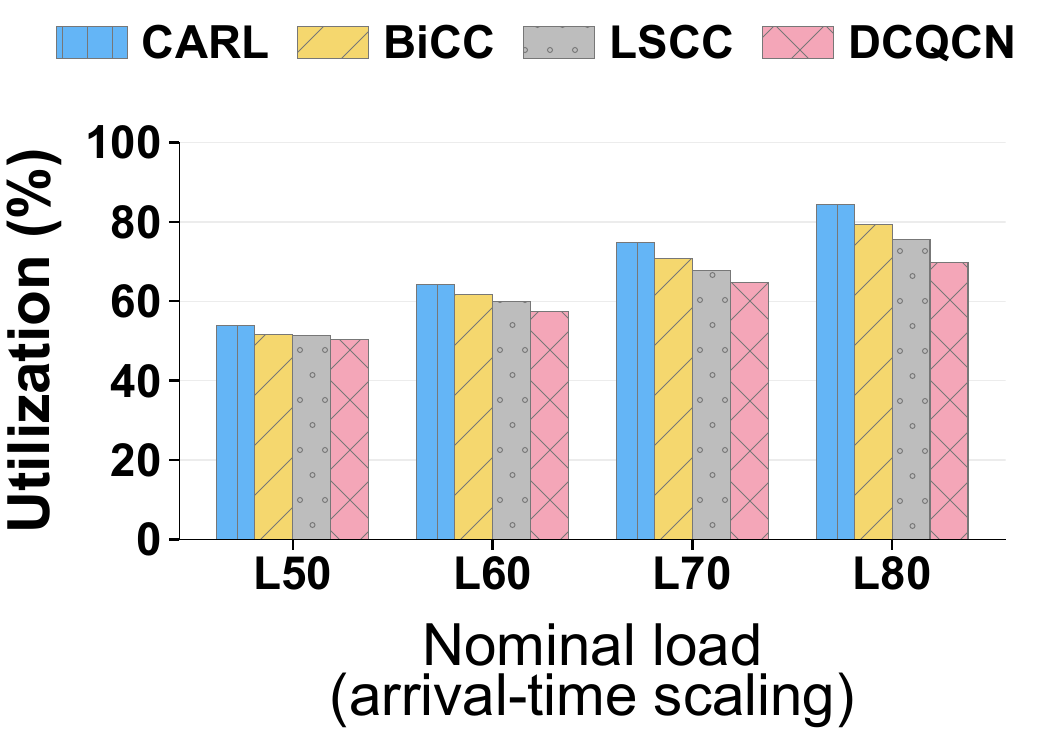}%
        \end{minipage}}%
  \caption{WAN wire utilization under varying
  offered loads at an 8-ms WAN RTT.}
  \label{fig:carlx-load-util}
    \vspace{8pt}
\centering
      \subfloat[WebSearch]{%
        \begin{minipage}[b][28mm][b]{0.485\linewidth}%
            \centering
            \includegraphics[width=\linewidth,height=28mm,keepaspectratio]
                {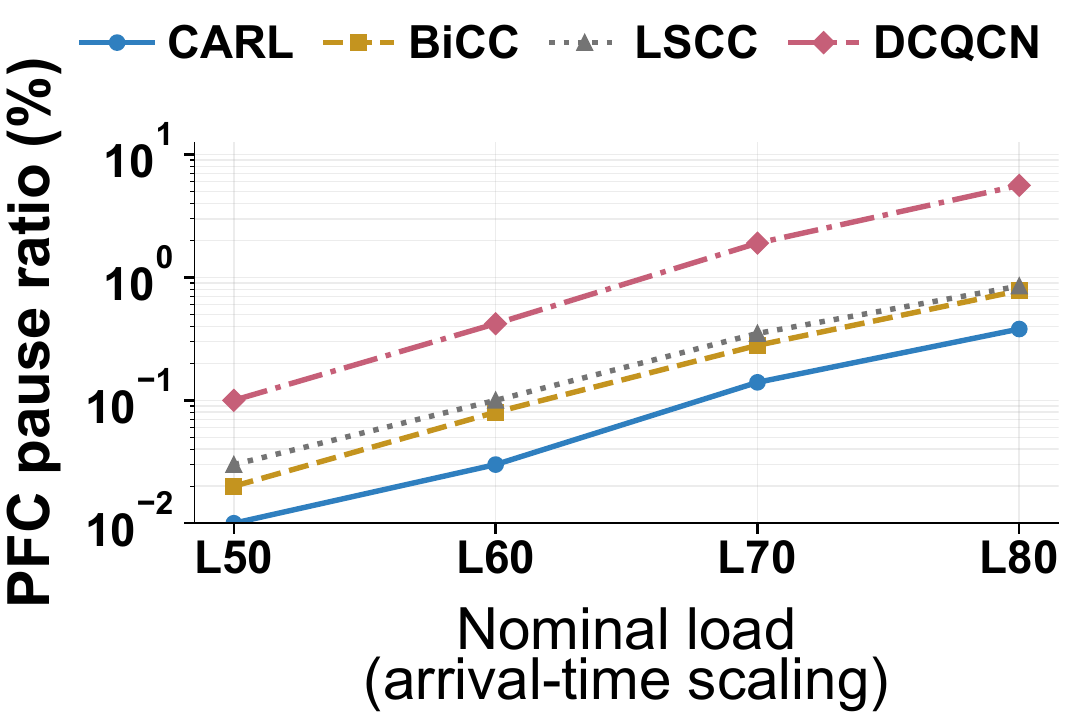}%
        \end{minipage}}%
    \hfill
    \subfloat[AliStorage]{%
        \begin{minipage}[b][28mm][b]{0.485\linewidth}%
            \centering
            \includegraphics[width=\linewidth,height=28mm,keepaspectratio]
                {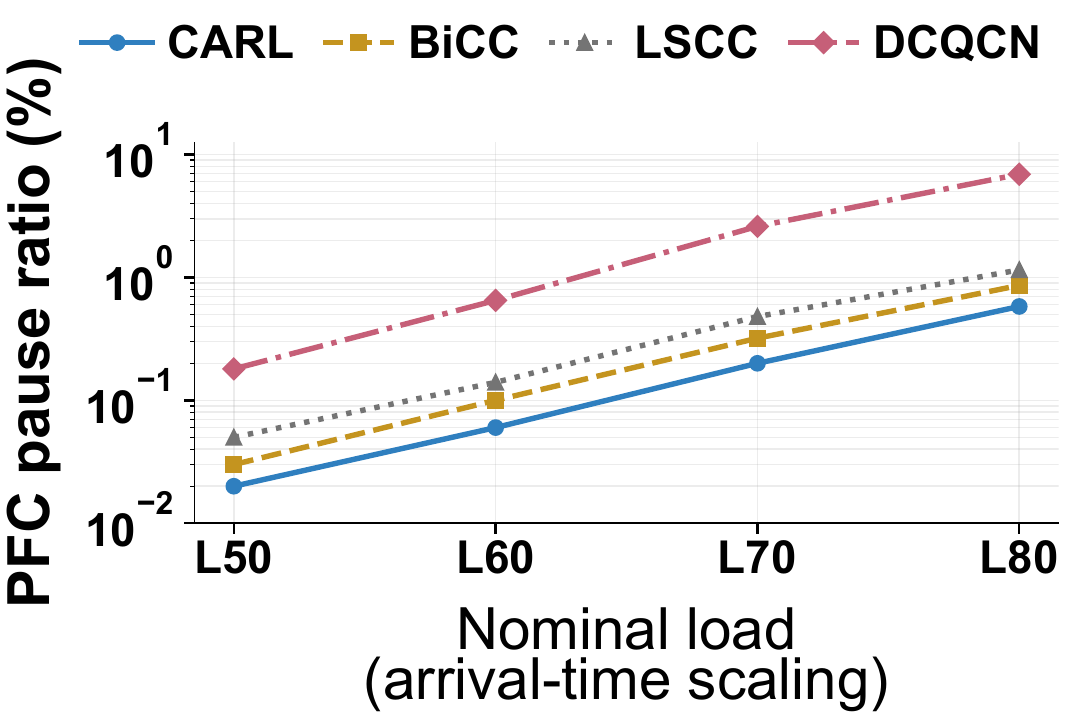}%
        \end{minipage}}%
  \caption{PFC pause ratio under varying
  offered loads at an 8-ms WAN RTT (log scale).}
  \label{fig:carlx-load-pfc}
  \end{minipage}
\end{figure*}

\textbf{Mice-flow latency.}
As shown in Fig.~\ref{fig:carlx-load-small-mean},
\textsc{CARL} maintains low mean mice-flow
FCT with limited sensitivity to increasing
offered load.
From L50 to L80, its mean FCT increases by
approximately 2.5\% and 1.6\% for WebSearch
and AliStorage, respectively, compared
with 41.6\% and 19.3\% under DCQCN.
At L80, \textsc{CARL} achieves mean mice-flow
FCTs of approximately 8.70~ms and 8.49~ms
for the two workloads, reducing those of
DCQCN by approximately 39.2\% and 18.4\%.
Relative to BiCC and LSCC, its mean FCT
reductions range from approximately 7.4\%
to 15.5\% across the two workloads.

The benefits of \textsc{CARL} become more
pronounced in tail latency as traffic contention
increases.
Fig.~\ref{fig:carlx-load-small-p99} shows that,
at WebSearch L80, \textsc{CARL} achieves
a mice-flow P99 FCT of 10.40~ms, reducing
those of BiCC, LSCC, and DCQCN by 29.7\%,
35.0\%, and 70.8\%, respectively.
For AliStorage, its P99 FCT is 10.00~ms,
corresponding to reductions of 20.0\%,
17.4\%, and 38.7\% relative to the same baselines.

As the offered load increases, newly arriving
flows face greater competition from ongoing
bulk transfers at the shared WAN egress.
Bounded prefix protection and waiting-aware
scheduling are designed to reduce the waiting
time of early-flow data, particularly for
short flows experiencing prolonged queueing.
The improvements in mean FCT, together with
the larger reductions in P99 FCT, indicate
that \textsc{CARL} improves average short-flow
performance while alleviating high-latency
outcomes.
The larger latency reductions relative to
DCQCN under WebSearch are consistent with
the distinct flow-size distributions shown
in Fig.~\ref{fig:carlx-workload-dist},
suggesting that the benefits of differentiated
WAN service depend on the underlying traffic mix.

\textbf{Elephant-flow performance.}
Fig.~\ref{fig:carlx-load-large-mean} presents
mean elephant-flow FCT under increasing offered
load.
At WebSearch L80, \textsc{CARL} achieves
a mean elephant-flow FCT of 31.43~ms,
reducing that of DCQCN (39.20~ms) by 19.8\%.
Compared with BiCC and LSCC, \textsc{CARL}
reduces mean mice-flow FCT by approximately
7.4\% and 15.5\%, and P99 mice-flow FCT
by 29.7\% and 35.0\%, respectively, while
mean elephant-flow FCT increases by
6.2\% and 5.5\%.
For AliStorage at L80, \textsc{CARL} achieves
approximately 11.8~ms, about 26\% lower than
DCQCN (16.0~ms) and about 5--6\% higher than
BiCC and LSCC.

These results illustrate the service differentiation
achieved by \textsc{CARL}: bounded prefix
protection favors early-flow data, while
waiting-aware arbitration retains transmission
opportunities for subsequent traffic.
At L80, \textsc{CARL} achieves lower mean
elephant-flow FCT than DCQCN for both workloads,
alongside improvements in both mean and tail
mice-flow FCT.

The combined mice-flow and elephant-flow results
further illustrate the performance trade-off at
high offered load.
At WebSearch L80, the difference between the P99
and mean mice-flow FCTs of \textsc{CARL} is
approximately 1.70~ms.
Compared with DCQCN, \textsc{CARL} reduces
mice-flow P99 FCT by 25.20~ms and mean
elephant-flow FCT by 7.77~ms.
Relative to BiCC and LSCC, the reductions in
mice-flow tail latency are substantially larger
in percentage terms than the increases in mean
elephant-flow FCT.
This performance trade-off is consistent with the
allocation of WAN service to early-flow data
under mixed-flow contention.
In WebSearch, larger flows account for a greater
share of the transferred bytes, as illustrated in
Fig.~\ref{fig:carlx-workload-dist}(b).
Consequently, the coexistence of short-flow
arrivals and sustained bulk transfers makes
differentiated service particularly relevant to
the observed mice-flow tail latency.

\textbf{WAN utilization and PFC.}
As shown in Fig.~\ref{fig:carlx-load-util},
\textsc{CARL} achieves the highest WAN wire
utilization across the evaluated loads.
At L80, its utilization reaches 85.57\%
and 84.29\% for WebSearch and AliStorage,
respectively, exceeding DCQCN by 12.42 and
14.59 percentage points.

Fig.~\ref{fig:carlx-load-pfc} further shows that
PFC pause ratios increase with offered load,
while \textsc{CARL} consistently exhibits
the lowest pause ratio.
At L80, \textsc{CARL} maintains pause ratios of
approximately 0.38\% and 0.58\% for WebSearch
and AliStorage, respectively, compared with
5.6\% and 6.9\% under DCQCN.
Under heavier traffic, near-source feedback regulates
persistent host injection, while window adjustment limits
new WAN admissions when downstream forwarding is constrained.
The work-conserving scheduler uses available WAN service
whenever eligible packets exist. The high utilization and
low pause ratios are consistent with this coordination
under increasing traffic contention.

Taken together, the distance and load sweeps
demonstrate that \textsc{CARL} improves both
mean and tail mice-flow FCT, limits the growth
of average mice-flow latency under increasing
offered load, and maintains high WAN wire
utilization and low PFC pause ratios while
retaining competitive elephant-flow performance.

%% file: related_work.tex
\textbf{Intra-DC RDMA congestion control.}
Datacenter congestion control schemes differ in where they
detect contention and how quickly they can change a sender's
rate. In DCQCN, a switch marks packets with ECN, and the
receiver notifies the sender to reduce its
rate~\cite{carlx_dcqcn2015}. Bolt shortens this feedback
path by allowing a congested switch to signal the sender
directly~\cite{carlx_bolt2023}. Poseidon uses in-band
telemetry to give endpoints more detailed information
about conditions along the path~\cite{carlx_poseidon2023}.

Receiver-driven schemes exploit the receiver's view of
competing transfers. RCC distinguishes congestion at the
last hop from contention elsewhere in the
fabric~\cite{carlx_rcc2023}. SIRD also accounts for
contention at the sender when allocating transmission
credits to incoming transfers~\cite{carlx_sird2025}.
Other studies examine how congestion detection and rate
control interact with backpressure in lossless
Ethernet~\cite{carlx_tcd2023,carlx_lossless2024}.

At a shared WAN egress, a short flow may already be
waiting behind packets from several elephant flows by
the time the senders reduce their rates. A rate reduction limits subsequent
arrivals but leaves the order of queued packets unchanged.
\textsc{CARL} therefore combines feedback to senders with
local scheduling at the source DCI.

\textbf{Inter-DC RDMA congestion control.}
Long propagation delays have motivated control loops at
datacenter boundaries. BiCC provides local congestion
feedback at the source DCI and uses per-destination
forwarding windows at the receiving DCI. Virtual output
queues allow traffic to other destinations to proceed when
one destination is congested~\cite{carlx_bicc2024}.
LSCC uses the forwarding rate and ingress queue occupancy
at the destination DCI to estimate how much traffic the
source should send. The source DCI uses the reported rate as the
service rate of a virtual queue and signals senders when
that queue builds up~\cite{carlx_lscc2024}.

ATC addresses contention between local and long-haul
traffic at both datacenter boundaries~\cite{carlx_atc2025}.
THEMIS examines the unfairness that arises when local and
remote senders receive congestion signals at different
times~\cite{carlx_themis2025}. LRCC, CSCC, and Fast Control
Loops explore how to shorten or coordinate feedback over
long paths~\cite{carlx_lrcc2025,carlx_cscc2026,carlx_fastloops2025}.
Related work uses in-band telemetry to guide rate control
or intervenes in the network to relieve remote
congestion~\cite{carlx_intcc2026,carlx_rice2026}.

Long-haul RDMA also requires reliable delivery across the
WAN. Swing relays PFC signals and Bifrost extends RoCE
across datacenters~\cite{carlx_swing2023,carlx_bifrost2023}.
SDR-RDMA addresses reliable RDMA transmission over
wide-area paths~\cite{carlx_sdrrdma2025}, while LR2
and SAIL enlist the network in loss recovery over long
distances~\cite{carlx_lr2_2026,carlx_sail2026}.
The deployment of RDMA in Azure Storage illustrates the
importance of reliable transport for large-scale storage
services~\cite{carlx_azure2023}.

Mice and elephant flows can experience very different
queueing delays even when both traverse the same WAN path.
A bulk transfer can occupy most of the admission window
before a short request arrives. Building on the control framework
of BiCC and LSCC, \textsc{CARL} coordinates two decisions
at the source DCI. It uses destination feedback to set the total
admission limit and flow progress to determine how much
of that limit continuing transfers may use.

\textbf{Differentiated traffic scheduling and isolation.}
PIAS starts each flow at the highest priority and
progressively demotes it as the number of bytes sent
crosses successive thresholds. All senders use the same
thresholds derived from datacenter-wide traffic
statistics~\cite{carlx_pias2015}. Like PIAS, \textsc{CARL}
requires no prior knowledge of final flow sizes. The two
schemes differ in how they limit preferential service.
In \textsc{CARL}, the source DCI sets the length of each
flow's protected prefix based on the backlog of protected
packets at flow arrival. As this backlog grows, the DCI
assigns shorter prefixes to new flows without changing
the prefixes of existing flows.

QClimb uses a lower bound on flow size to select an initial
queue and promotes a flow as its transmitted byte count
approaches that bound~\cite{carlx_qclimb2024}.
\textsc{CARL} needs no such bound. The source DCI checks
whether the first byte of each packet falls within the
flow's protected prefix. SaDRA uses flow size estimates
to set initial priorities and demotion
thresholds~\cite{carlx_sadra2025}. Without predicting
which flows will finish early, \textsc{CARL} gives
priority to the initial packets of both short requests
and bulk transfers. A short request may finish within
its protected prefix. Beyond their prefixes, bulk
transfers share service through deficit round robin (DRR).

STORM schedules RDMA requests at the RNIC using the
remaining size of the head-of-line request and the
backlog of each queue pair (QP)~\cite{carlx_storm2026}.
\textsc{CARL} schedules packets at the source DCI, where
traffic from multiple hosts converges on a shared WAN
egress. Among eligible packets at the heads of protected
queues, the DCI normally selects the one with the smallest
payload offset. If any of these packets has waited beyond
the threshold, the DCI gives precedence to the packet
with the longest accumulated eligible waiting time.

PrioPlus assigns a delay range to each priority level
to guide sender rate adjustments~\cite{carlx_prioplus2025}.
By controlling the service order of packets already
queued at the source DCI, \textsc{CARL} can serve a short
request before senders adjust their rates. P2CS varies
the probability of congestion signaling with packet
priority~\cite{carlx_p2cs2026}. \textsc{CARL} uses flow
progress and persistent backlog to trigger near-source
feedback, so a brief burst from a new flow alone does
not trigger a local rate reduction.

Across datacenters, Slark uses local traffic information
to allocate bandwidth to coflows with
deadlines~\cite{carlx_slark2025}. \textsc{CARL} schedules
individual RDMA flows at the WAN egress without requiring
applications to specify coflow deadlines. LCMP combines
path quality estimates with congestion signals to select
paths for long-haul RDMA flows~\cite{carlx_lcmp2026}.
Once paths have been selected, \textsc{CARL} determines
how flows that share a WAN egress divide transmission
opportunities and admission window space.

Even a short request at the head of its queue must wait
if earlier transmissions occupy the entire admission
window. \textsc{CARL} therefore uses flow progress to
guide both scheduling and WAN admission. The source DCI
adjusts the shared window based on forwarding progress
and buffer pressure at the destination. Within this
window, it caps the share available to traffic beyond
the protected prefix, reserving space for early data.
When both classes are eligible, ongoing transfers retain
transmission opportunities even during bursts of short
requests.

%% file: conclusion.tex
We presented \textsc{CARL}, a flow-progress-aware
coordinated congestion control scheme for cross-datacenter
RDMA. At a shared WAN egress, a short flow can wait
even at the head of its queue if earlier transfers
have filled the admission window. \textsc{CARL} therefore
uses flow progress to guide both packet scheduling and
WAN admission. Without knowing final flow sizes, it
gives a limited amount of initial data priority and
reserves window space for it while preserving service
for ongoing transfers. In NS3 simulations with WebSearch
and AliStorage, \textsc{CARL} reduced mice-flow P99 FCT
by up to 73.3\%, 29.7\%, and 35.0\% relative to DCQCN,
BiCC, and LSCC, respectively. Across the tested
configurations, \textsc{CARL} achieved the highest WAN
link utilization and the lowest PFC pause ratio among
the four schemes. The largest observed increase in mean
elephant-flow FCT relative to BiCC or LSCC was about 7\%.